\documentclass[
notitlepage,
floatfix,
aps,pra,
reprint,
twocolumn,
]{revtex4-2}
\usepackage[lmargin=.7in,rmargin=.7in,tmargin=.7in,bmargin=1in]{geometry}

\usepackage{amsmath}
\usepackage{amssymb}
\usepackage{amsthm}
\usepackage{physics}
\usepackage{geometry}
\usepackage{braket}
\usepackage{natbib}
\usepackage{xcolor}
\usepackage{hyperref}
\usepackage{dsfont}
\usepackage{graphicx}
\usepackage{comment}
\usepackage{algorithm}
\usepackage{algpseudocode}
\makeatletter\def\ftype@algorithm{8}\makeatother
\usepackage{amsmath,amssymb}

\newcommand{\rg}{G}
\newcommand{\Rbb}{\mathbb{R}}

\newcommand{\OC}{\mathcal{O}}
\newcommand{\Ubb}{\mathbb{U}}
\newcommand{\Ebb}{\mathbb{E}}
\newcommand{\Uu}{U_*}
\newcommand{\ad}{^\dagger}

\newcommand{\ketbraq}[1]{\ketbra*{#1}{#1}}
\newcommand{\vep}{\varepsilon}
\newtheorem{prop}{Proposition}
\newtheorem{theorem}{Theorem}
\newtheorem{lemma}{Lemma}
\floatname{algorithm}{Quantum Algorithm}

\begin{document}

\title{Approaching ergotropy through Riemannian optimization}
\author{Andrew Wright}
\author{Kasidit Srimahajariyapong}
\author{Marek Gluza}
\email{marekludwik.gluza@ntu.edu.sg}
\affiliation{Nanyang Quantum Hub, School of Physical and Mathematical Sciences, Nanyang Technological University, 639673 Singapore}
\begin{abstract}
Ergotropy is the maximal amount of mean energy, interpreted quantum thermodynamically as work, that can be extracted from a quantum system through a unitary operation. 
In this work, Riemannian gradient descent allowed us to recursively synthesize unitaries converging to the ergotropy value.
We identified analytically that state purity and Hamiltonian non-degeneracy govern the efficacy of the resulting double-bracket quantum algorithm, DB-ergotropy.
Extracting ergotropy exactly is believed to be inefficient in general but 
numerical simulations show that even for Haar-random states  just a few DB-ergotropy steps achieve a sizable fraction of ergotropy.
DB-ergotropy relies only on Hamiltonian evolutions and density-matrix exponentiation, so few-step implementations are possible in the near-term and could enable experimental studies of quantum thermodynamics beyond small systems.
Our results showcase a general program combining double-bracket quantum algorithms with quantum dynamic programming to construct quantum information processing protocols for quantum thermodynamics.
\end{abstract}
\maketitle
\vspace{0.5cm}

\textit{Ergotropy.---}
Consider a scenario where a quantum system with a Hamiltonian $H$ and a state $\varrho_0$ is evolved by a unitary operation $U$ such that the mean energy is decreased from $E=\Tr(\varrho_0 H)$ to $E_U=\Tr(U\varrho_0 U\ad H)$.
If we were to operate an engine fueled by the mean energy of that system then the operation $U$ would facilitate \textit{work extraction}~\cite{Allahverdyan_2004, Skrzypczyk_2014, Gallego_2016, Brand_o_2013, Horodecki_2013}.
The maximal such decrease \begin{equation}
\mathcal{E}(\varrho_0) = \text{Tr}(\varrho_0 H) - \min_U\text{Tr}(U\varrho_0 U ^\dagger H)\ 
\end{equation}
has been termed  \textit{ergotropy}~\cite{Allahverdyan_2004,cmp/1103901491,Lenard1978,Campaioli_2024, Vinjanampathy_2016, Biswas_2022}.
It is instructive to use the eigendecompositions  $\varrho_0 = \sum_{i=1}^D p_i \ket{p_i}\bra{p_i}$ and $H = \sum_{i=1}^D \lambda_i \ket{\lambda_i}\bra{\lambda_i}$
to define the unitary
\begin{equation}
    \Uu = \sum_{i=1}^D \ket{\lambda_i}\bra{p_i}\ .
    \label{eq:optimal U}
\end{equation}
If the eigenvalues of $\varrho_0$ have been sorted in decreasing order $p_i\ge p_{i+1}$ and the eigenvalues of $H$ in increasing order $\lambda_i \leq \lambda_{i+1}$ 
then $\Uu$ achieves work extraction in amount equal to ergotropy and brings the initial state into the passive state~\cite{cmp/1103901491,Lenard1978}.

This optimal operation $\Uu$ removes all quantum coherence in the eigenbasis of $H$ and then sorts the probability distribution $\{p_{i}\}$ to associate the small eigen-energies $\lambda_i$ with large probabilities $p_i$. The former aspect is well studied in the resource theory of coherence~\cite{Baumgratz_2014, Streltsov_2017} and how it contributes to ergotropy~\cite{Francica_2020}, and the latter is similar to algorithmic cooling~\cite{boykin2002,schulman2005,Alghadeer2026} but without changing the entropy of the target state.

\textit{Difficulties in ergotropic work extraction---}The unitary $\Uu$ presents solely academic value when it comes to \textit{performing} work extraction:
First, we should notice that when $\varrho_0 = \ketbra{\psi}{\psi}$ is pure then finding the ergotropy is equivalent to finding the ground state energy $\lambda_0$, a task believed to be inefficient for quantum computers~\cite{Kitaev2002Classical, kempe2005complexitylocalhamiltonianproblem}. 
Second, implementing $\Uu$ faces the orthogonality catastrophe~\cite{PhysRevLett.18.1049}: for a pure $\varrho_0$, $\Uu$ must output an eigenstate, yet many-body eigenstates appear Haar-random~\cite{HUANG2019594} and are exponentially dense~\cite{brandao2015equivalencestatisticalmechanicalensembles,cramer2026berryesseenboundquantumlattice}, so small implementation errors can degrade the work extraction.

This suggests that extracting sizable \textit{portions} of ergotropy is more meaningful for an efficient, stable and practical protocol.
We consider the mean energy cost function
\begin{equation}
    \mathcal L(U) =\text{Tr}(U\varrho_0 U ^\dagger H)\ \label{L cost}\ ,
\end{equation}
to measure how an operation $U$ helps in work extraction.
We denote the idle process by the identity matrix $\mathbb{I}$ and thus  have $\mathcal E(\varrho_0)=\mathcal L (\mathbb{I}) - \min_U \mathcal L (U)$.
We will say that any operation $U$ such that $\mathcal{L}(U)\le \mathcal{L}(\mathbb{I})$ performs \textit{ergotropic work extraction} (EWE).

\textit{Contribution.---}We approach EWE as an optimization over the unitary group and minimize $\mathcal L(U)$ utilizing Riemannian gradient descent.
We then turn this perspective into a double-bracket quantum algorithm~\cite{Gluza_2024, gluza2026double, zander2025role, kolotouros2026quantumdoublebracketalgorithmimaginarytime, Schwartzman_2026, Suzuki_2025, srimahajariyapong2026autonomousquantummachinelearning,xiaoyue2024strategiesoptimizingdoublebracketquantum, ito2026quantumcomplexityancillafreeunitary, rahman2026doublebracketquantumalgorithmspreparing, saem2026simultaneouscomputationmultipleexcited, wright2026doublebracketquantumalgorithmsthermal, Alghadeer2026, arcialopez2026quantumcompatibleriemannianconjugategradient, Robbiati_2026, suzuki2026groversalgorithmapproximationimaginarytime} for ergotropy (DB-ergotropy, see Alg.~\ref{Algo:DB ergotropy}) which implements steps of Riemannian gradient descent through group commutators~\cite{Gluza_2024} and state-to-Hamiltonian transformations~\cite{Lloyd_2014, Kimmel_2017,wada2025statetohamiltonianconversioncopies}.
Thus DB-ergotropy needs only copies of the unknown state $\varrho_0$, evolutions under $H$, and SWAP gates

We show that the passive state is the only stable stationary point and all others are unstable, so the descent reaches it for almost all initial states. We then give a learning rate that guarantees a decrease of energy at every step (Proposition~\ref{prop:guarantee energy decrease}). 
For Haar-random states of $L$ qubits whenever $H$ is local then the expected work reduction after a single step is $\Omega(\sqrt{\gamma L})$  with $\gamma$ the purity of the state (Theorem~\ref{thm:haar}). 
Even after accounting for the approximation errors, one DB-ergotropy step reduces the energy on average by at least half of this guarantee and requires $\mathcal{O}(\sqrt{L}/\gamma^{5/2})$ copies of $\varrho_0$ (Theorem~\ref{thm:copies_main}).
In accordance with computational hardness of EWE, recursive DB-ergotropy calls require the number of $\varrho_0$ copies to grow exponentially with the number of steps.

\textit{Riemannian gradient descent for EWE.---}The cost function $\mathcal{L}(U):$ $\Ubb(D)\to\Rbb$ takes as argument unitary matrices $U$ and serves to optimize over the set of unitary matrices, the unitary group $\Ubb(D)$,
which is a Riemannian manifold.
Here instead of points $x$ as in Euclidean space, the points will be unitary matrices $U$.
While in Euclidean space we speak of straight lines, in $\Ubb(D)$ we will speak of \textit{geodesic} curves given by $U(s) = e^{sA}U_0$. 
Here, $A=-A^\dagger$ is anti-Hermitian and serves as the \textit{fixed direction} of the geodesic `line', while $U_0 \in \Ubb(D)$ is its `point' of origin.

Just as a derivative $f'(x)$ of a regular function $f(x)$ depends on the position $x$, the generalization of a derivative to a Riemannian manifold, in particular to $\Ubb(D)$, will depend on the `position'.
Moreover, it needs to be understood that the `velocity' vector must point tangentially to the manifold, so as to move a `point' \textit{along} the manifold, rather than away from it.

For $\Ubb(D)$, the Riemannian gradient $\rg_U$ at `point' $U$ for the EWE cost function is given by~\cite{SCHULTE_HERBR_GGEN_2010, Wiersema_2023, helmke1996, gluza2026double, zander2025role}
\begin{equation}
   \rg_U = -[U\varrho_0 U^\dagger,H]\ .
   \label{gradient GU}
\end{equation}
Then we can restrict the EWE cost function to the argument $s$ by setting $f(s)=\mathcal{L}(U(s))$ and a calculation results in
\begin{align}
\label{eq:f-prime}
    f'(0) = \langle A, G_U\rangle\ ,
\end{align}
where we identified the Hilbert-Schmidt scalar product $\langle A, G_U\rangle = \Tr(A G_U^\dagger)$ and used cyclicity of the trace.    
This can be further understood as $f'(0) = \nabla_Af(U)$, i.e. we obtained the directional derivative via a projection of the trial direction $A$ onto $G_U$ in the Hilbert-Schmidt scalar product---which is the defining property of the Riemannian gradient~\cite{Wiersema_2023, helmke1996, Absil2008}.

We obtain the \textit{Riemannian} gradient descent for EWE by setting in each step the trial direction $A$ to equal the opposite direction of the gradient, i.e., $A=[U\varrho_0 U^\dagger,H]$. 
This ensures that
\begin{equation}
         \mathcal{L}(U)- \mathcal{L}(e^{sA}U)  = s\|[U\varrho_0 U^\dagger,H]\|_{2}^2 + \mathcal{O}(s^2)\ ,
\end{equation} 
which brings us to our first main result: The initial stages of unitary geodesics in the direction of the Riemannian gradient facilitate EWE.

 \textit{DB-ergotropy.---}We next propose a protocol for approximating the Riemannian gradient by discretizing the continuous gradient flow through the following recursion
 \begin{equation}
     \varrho_{k+1} = e^{s[\varrho_k,H]} \varrho_k e^{-s[\varrho_k,H]}\ .
 \end{equation}
 Here, we denote $\varrho_k$ the state after $k$ steps of the recursion and we start at $k=0$ with $\varrho_0$ corresponding to our initial state and $s$  is the learning rate parameter~\cite{OLS}.
 In general, the commutator is not directly implementable  on a quantum computer. 
 We instead use a product formula approximation~\cite{Gluza_2024}
 \begin{equation}
 \label{eq:product formula}
 \begin{split}
          U_k &= \left(e^{i\sqrt{s/N}H}e^{i\sqrt{s/N}\varrho_k}e^{-i\sqrt{s/N}H}e^{-i\sqrt{s/N}\varrho_k}\right)^N\\
          &= e^{s[\varrho_k,H]} + \mathcal{O}(s^{3/2}/\sqrt{N})\ ,
 \end{split}
 \end{equation}
which alternates Hamiltonian simulation~\cite{childs2010, Berry_2015, childs2012, childs2021, Childs_2019} with exponentials of the state $\varrho_k$.
The latter can be synthesized from copies of the state through density-matrix exponentiation (DME)~\cite{Lloyd_2014,Kimmel_2017, Go_2025, wada2025statetohamiltonianconversioncopies, kjaergaard2022, Alghadeer2026}. This method couples a copy of a state $\varrho$ in an ancillary register $A$ to the target $\sigma$ through the SWAP operator for a short time $\tau$, and then discards the register. The resulting channel is
\begin{equation}
\label{eq:DME channel}
\begin{split}
    &\Tr_A\!\left(e^{-i\tau \text{SWAP}}(\varrho\otimes\sigma)e^{i\tau \text{SWAP}}\right) \\
    &= \cos^2(\tau)\,\sigma+\sin^2(\tau)\,\varrho-i\sin(\tau)\cos(\tau)[\varrho,\sigma] \\
    &= e^{-i\tau\varrho}\sigma e^{i\tau\varrho}+\mathcal{O}(\tau^2)\ .
\end{split}
\end{equation}
Longer times $t$ are reached by repeating the channel $M$ times with $\tau=t/M$, each time with a new copy of $\varrho$.

Next, we explain how to exponentiate $\varrho_k$ using only the initial state $\varrho_0$. As $\varrho_k$ is obtained from $\varrho_0$ by applying $U_0,\dots,U_{k-1}$, we have
\begin{equation}
    e^{i\sqrt{s/N}\varrho_k} = U_{k-1}\dots U_0 e^{i\sqrt{s/N}\varrho_0} U_0^\dagger\dots U_{k-1}^\dagger\ .
\end{equation}
This is summarized in Alg.~\ref{Algo:DB ergotropy} which is our second main result.

Given access to copies of $\varrho_0$, we can implement the previous operations. Note that the number of queries of DME scales exponentially with the number of steps due to its recursive structure, similarly to Ref.~\cite{Son_2025}. More precisely, the total number of calls grows as $\mathcal{O}((2N)^k)$ which requires $\mathcal{O}((2NM)^k)$ copies of $\varrho_0$. 

\begin{algorithm}[t]
\caption{DB-ergotropy}
\label{alg:db-ergotropy}
\begin{algorithmic}[1]

\Statex
\textbf{Input:} Copies of $\varrho_0$; Hamiltonian evolutions $e^{\pm i t H}$; number of steps $K$; learning rates $s_0,\dots,s_{K-1}$; number $N$ of Trotter steps; number $M$ of required copies in DME. 
\Statex
\textbf{Output:} One copy of $\varrho_K$
\Statex

\Function{Prepare}{$k$} \Comment{return one copy of $\tilde{\varrho}_k$}
  \If{$k=0$}
    \State \Return copy of $\varrho_0$
  \Else
    \State $\sigma \gets \Call{Prepare}{k-1}$ 
    \State $t \gets \sqrt{s_{k-1}/N}$
  \For{$n = 1,\dots,N$} 
  \Comment{approximate $U_k$}

    \State $\sigma \gets \Call{DME}{k-1,\, t,\, \sigma}$ 
    \Comment{$\approx e^{-it\tilde\varrho_{k-1}}\sigma e^{it\tilde\varrho_{k-1}}$}
    \State $\sigma \gets e^{-itH}\sigma e^{itH}$
    \State $\sigma \gets \Call{DME}{k-1,\, -t,\, \sigma}$ 
    \Comment{$\approx e^{it\tilde\varrho_{k-1}}\sigma e^{-it\tilde\varrho_{k-1}}$}
    \State $\sigma \gets e^{itH}\sigma e^{-itH}$
  \EndFor
  \EndIf
  \State \Return $\sigma$
\EndFunction

\Statex
\Function{DME}{$j,\, t,\, \sigma$} 
\Comment{approximate ${e^{-it\tilde{\varrho}_j}\sigma e^{it\tilde{\varrho}_j}}$}

  \For{$m = 1,\dots,M$}
    \State $\omega \gets \Call{Prepare}{j}$ 
    \State $\sigma \gets \operatorname{Tr}_A\!\big[e^{-i(t/M)\text{SWAP}}(\omega\otimes\sigma)\,e^{i(t/M)\text{SWAP}}\big]$ 
  \EndFor
  \State \Return $\sigma$
\EndFunction

\Statex
\Statex \textbf{Cost:} each  $\Call{PREPARE}{k}$ consumes one copy of $\tilde\varrho_{k-1}$ and $2NM$ ancilla copies in DME calls, so
one copy of $\tilde\varrho_K$ consumes $(2NM+1)^K$ copies of $\varrho_0$. No tomography required.
\end{algorithmic}
\label{Algo:DB ergotropy}
\end{algorithm}

\textit{Riemannian optimization landscape.---}The parameter $s$ in DB-ergotropy has the meaning of a learning rate and, just as in ordinary gradient descent, its adjustment can depend on the specific instance.
Before we come to quantitative numerical examples let us discuss a qualitative perspective on assigning it.

First, we cannot initialize the Riemannian gradient descent at any $\varrho_0$ that commutes with $H$. These points are \textit{stationary points} of the gradient in Eq.~\eqref{gradient GU} because then $G_{\mathbb{I}} = [\varrho_0,H]=0$.
This situation is a normal feature of optimization. 

Second, for any $\varrho_0$, $G_{\Uu}=0$ signifies the termination of optimization in the global optimum. We can understand that $\Uu$ is special by considering the Hessian of $\mathcal{L}(U_*)$ 
\begin{equation}
    \text{Hess}(A,A) = 2\sum_{i<j} (\lambda_i-\lambda_j)(p_j-p_i) |A_{i,j}|^2\ ,
\end{equation}
which is obtained by taking the second derivative along a direction $A$ in analogy with Eq.~\eqref{eq:f-prime}.
This expression is derived  in App.~\ref{appx:landscape} and involves the energy eigenbasis $A_{i,j} =\bra{\lambda_i}A\ket{\lambda_j}$. 
At $U_*$ the eigenvalues $p_i$ and $\lambda_i$ are sorted as in Eq.~\eqref{eq:optimal U} so for any $A$ the Hessian is positive which signifies that it is a minimum.

For other stationary points, the curvature expressed through the Hessian will not be positive in all directions because it could happen that when $\lambda_i\le \lambda_j$, $p_i\leq p_j$ and $A=|\lambda_j\rangle\langle \lambda_i|-|\lambda_i\rangle\langle \lambda_j|$ would yield $\text{Hess}(A,A)\le 0$.
Such stationary points appear in related quantum Riemannian optimizations~\cite{zander2025role} and have the geometric meaning of saddle points.
Thus, $\Uu$ is a special stationary point because it is stable in all directions.

Assuming no degeneracies, EWE optimization has $D!$ stationary points which might suggest that the Riemannian approach could be prone to getting stuck.
However, all non-optimal stationary points are saddle points or the maximum so little deviation in the unstable direction will drive the optimization further.
EWE satisfies the conditions in Refs.~\cite{lee2016gradientdescentconvergesminimizers,lee2017firstordermethodsavoidsaddle}, under which first-order methods avoid strict saddle points for almost all initializations.

These stationary points also have a thermodynamic meaning. Since they are exactly the states that commute with $H$, the state needs coherence in the energy eigenbasis in order to evolve. A state diagonal in this basis, whose ergotropy is purely incoherent~\cite{Francica_2020}, is left unchanged. For example, a qubit in its excited state of energy $E$ has ergotropy $E$, yet $[\varrho_0,H]=0$. As such states are not the minimum of the landscape, a small rotation that does not commute with $H$ creates enough coherence for our method to diverge away from these stationary points and continue decreasing in energy until convergence.

Summarizing, the insight into DB-ergotropy is that Riemannian descent converges to $\Uu$ for the majority of initial conditions, similarly to the convergence of double-bracket flows to excited states for almost all initial states~\cite{rahman2026doublebracketquantumalgorithmspreparing, saem2026simultaneouscomputationmultipleexcited}.

\textit{Guaranteed energy decrease.---}The landscape can, however, become effectively flat, which considerably slows convergence. This happens when the Hessian is small in every direction, i.e., when $(\lambda_i-\lambda_j)(p_i-p_j)\approx 0$ for all pairs $(i,j)$. Physically, each pair of levels must then be nearly degenerate in energy or nearly equally populated, so flat landscapes arise for Hamiltonians with highly degenerate spectra and for highly mixed states.

Due to the non-convexity of the problem, it is difficult to derive global convergence properties for any arbitrary state. We therefore analyze the performance of our method by deriving bounds on the possible energy decrease through a single step. First, one has to find a time-step $s$ that always enables work extraction. 
Building on previous derivations of a guaranteed learning rate~\cite{moore1994}, we have the following result.

\begin{prop}\textup{\textbf{(Guaranteed energy decrease)}}

    Given $\gamma = \Tr(\varrho_0^2)$, the learning rate 
    \begin{equation}
    s_* = \frac{\|[\varrho_0,H]\|_{2}}{2\sqrt{\gamma}\|[H,[\varrho_0,H]]\|_{2}}\ ,
    \label{eq:guarantee step}
\end{equation}
yields
    \begin{equation}
    \begin{split}
    \mathcal L(\mathbb{I})-\mathcal L(e^{s_*[\varrho_0,H]})\geq \frac{\|[\varrho_0,H]\|^3_{2}}{4\sqrt{\gamma}\|[H,[\varrho_0,H]]\|_{2}}\ .
    \end{split}
    \end{equation}
    \label{prop:guarantee energy decrease}
\end{prop}
The proof of this proposition is given in App.~\ref{app:lower bound work extraction}. We first note that the lower bound is always positive or 0, thus we never increase the energy. If the state commutes with $H$ the expression is ill-defined. This is consistent with the condition for stationary points. 

For pure states, the quantities $\|[\varrho_0,H]\|_{2}$ and $\|[H,[H,\varrho_0]]\|_{2}$ admit a statistical interpretation in terms of the energy distribution of $\varrho_0$. Let $\mu_k=\Tr\!\big[\varrho_0\,(H-\langle H\rangle)^k\big]$, with $\langle H\rangle=\Tr(\varrho_0 H)$, denote the $k$-th central moment of this distribution. The second moment is the energy variance $V=\mu_2=\Tr(\varrho_0 H^2)-\Tr(\varrho_0 H)^2$, and the normalized fourth moment defines the kurtosis $\kappa=\mu_4/\mu_2^2$, which quantifies the tailedness of the distribution. A direct computation for $\varrho_0=|\psi\rangle\langle\psi|$ gives
\begin{equation}
    \|[\varrho_0,H]\|_{2}=\sqrt{2V}\ , \qquad \|[H,[H,\varrho_0]]\|_{2}=V\sqrt{2\kappa+6}\ .
    \label{eq:pure moments}
\end{equation}
Substituting these expressions, the bound of Proposition~\ref{prop:guarantee energy decrease} becomes $\sqrt{V}/\big(2\sqrt{\kappa+3}\big)$. This matches the scaling of the optimal energy decrease for pure states, which is also $\OC(\sqrt{V})$~\cite{OLS}. Our bound, however, holds for mixed states as well, where the statistical interpretation of the commutators no longer applies.

The bound above is instance-dependent as it requires the norms of $[\varrho_0,H]$ and $[H,[H,\varrho_0]]$, which are not known for an uncharacterized state. To obtain a statement about typical behaviour, we consider Haar-random states $\varrho = U\varrho_0U^\dagger$ where $U$ drawn from the Haar measure. This models a system about which nothing is known except its purity $\gamma$, a setting where our oblivious protocol is more relevant. For random states, the ergotropy is also known to be extensive and to concentrate around its mean~\cite{hovhannisyan2024concentrationergotropy}. Using properties of expectations of Haar-random states, we can write $\|[\varrho_0,H]\|_2^2$ and $\|[H,[H,\varrho_0]]\|_2^2$ in terms of only the purity $\gamma$ and low moments of the spectrum of $H$~\cite{Mele_2024}.

\begin{theorem}\textup{\textbf{(Typical EWE)}}\label{thm:haar}
    Let $\varrho_0$ have purity $\gamma=\Tr(\varrho_0^2)$ and let $H$ be a Hamiltonian on a $D$-dimensional Hilbert space with spectral variance $\sigma_H = \frac{1}{D}\Tr(H^2)-\frac{1}{D^2}\Tr(H)^2$ and spectral kurtosis $\kappa_H =\Tr([H-\Tr(H)/D]^4)/({\sigma_H^2D})$. 
    The learning rate $s_*$ from Eq.~\eqref{eq:guarantee step} yields
    \begin{equation}
        \mathbb{E}_{U\sim\mathrm{Haar}}\left[\mathcal L(U)-\mathcal L( e^{s_*[U\varrho_0U^\dagger,H]}U)\right] \geq \frac{\alpha \sqrt{\sigma_H}}{2\sqrt{\gamma(\kappa_H+3)}}\ ,
    \end{equation}
    where $\alpha = \frac{D(D\gamma-1)}{D^2-1}$. 

\end{theorem}

\begin{figure}
    \centering
    \includegraphics[width=1.0\linewidth]{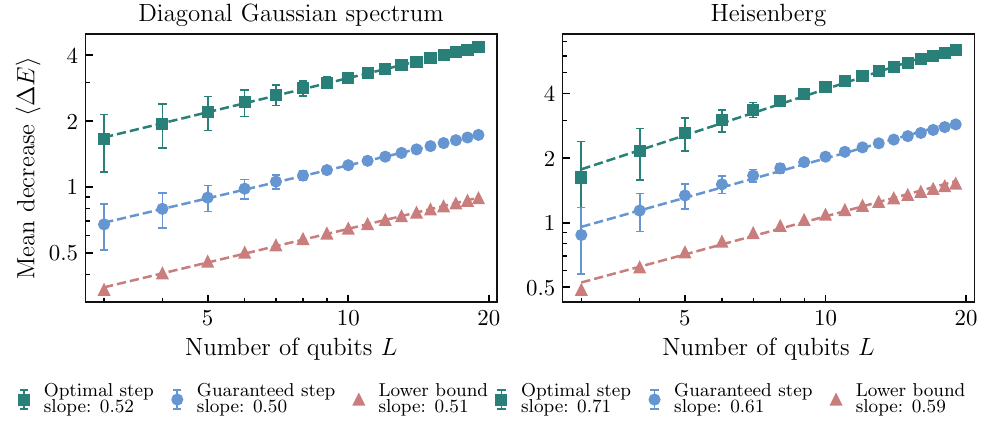}
    \caption{\textbf{Energy extracted by a single Riemannian gradient step from pure Haar-random states.} Mean energy decrease $\langle\Delta E\rangle$ as a function of the number of qubits $L$ (log--log scale) for two Hamiltonians: a diagonal Hamiltonian with Gaussian-distributed entries (left) and the Heisenberg model with uniform couplings (right). We compare the numerically optimal step size, the guaranteed step size $s_*$ of Eq.~\eqref{eq:guarantee step}, and the lower bound of Theorem~\ref{thm:haar}. Slopes of linear fits are given in the legend. Although the guaranteed step extracts less energy than the optimal one, it shows a similar scaling with $L$, close to the $\sqrt{L}$ predicted by Theorem~\ref{thm:haar}. Error bars give the spread over Haar samples and shrink as $L$ grows, consistent with the concentration of the energy decrease around its mean.}
    \label{fig:haar_scaling}
\end{figure}
Theorem~\ref{thm:haar} is our third main result about DB-ergotropy and the proof is in App.~\ref{App:energy haar}. The bound vanishes for the maximally mixed state as $\gamma=1/D$ giving $\alpha=0$. Because a maximally mixed state commutes with every Hamiltonian, the gradient is zero. The bound also increases monotonically with the purity. This together with the flatness of the saddle points of the ergotropy function for mixed states, reflects the difficulty of extracting work from highly mixed states.

Theorem~\ref{thm:haar} enables us to determine how much work can be extracted with respect to system size $L$. In App.~\ref{App:local moments}, we consider the moments of Hamiltonians on $L$ sites, written in the Pauli basis as $H=\sum_{i=1}^n c_iP_i$ with $n=\mathcal{O}(L)$ terms of bounded strength $|c_i| = \mathcal{O}(1)$. Since Pauli strings are traceless and orthogonal, $\sigma_H=\sum_i|c_i|^2=\Theta(L)$. We also bound the kurtosis assuming locality of the Hamiltonian. With these assumptions, the overall scaling of the expected energy decrease is then
\begin{equation}
     \mathbb{E}_{U\sim\mathrm{Haar}}\left[\mathcal L(U)-\mathcal L( e^{s_*[U\varrho_0U^\dagger,H]}U)\right] = \Omega\big(\sqrt{\gamma L}\big)\ ,
\end{equation}
so the extractable energy guaranteed by a single step grows at least as $\Omega(\sqrt{L})$. This growth with system size stems from the state-dependent update performed at each iteration of our protocol.

Fig.~\ref{fig:haar_scaling} presents a numerical simulation for pure Haar-random states of different sizes. We consider the Heisenberg Hamiltonian defined as
\begin{equation}
    H=\sum_{i=0}^{L-1}X_iX_{i+1}+Y_iY_{i+1}+Z_iZ_{i+1}\ ,
\end{equation}
and a diagonal Hamiltonian where the entries correspond to a Gaussian distribution with variance $L$, corresponding to the distribution of local systems as the system size grows~\cite{Hartmann_2004,Keating_2015}.
The average energy decrease is presented for multiple Haar samples using the learning rate in Eq.~\eqref{eq:guarantee step} and the optimal line-search solution~\cite{OLS}. We also plot the lower bound presented in Theorem~\ref{thm:haar}. We obtain an energy decrease that scales as the root of the system size as predicted by our bounds.

\textit{Copy complexity of DB-ergotropy.---}The guarantees above assume that the geodesic update $e^{s[\varrho_0,H]}$ is implemented exactly. In DB-ergotropy the state is unknown, so the only access to $\varrho_0$ is through its copies, and the update is approximated by two operations: the product formula of Eq.~\eqref{eq:product formula} and the DME channel of Eq.~\eqref{eq:DME channel}. Each of the $N$ product formula iterations calls DME twice, and each call uses $M$ copies, so that a single Riemannian gradient step consumes $2NM$ copies of $\varrho_0$.

Since each step only needs to lower the energy, we bound the energy error directly. We require it to be at most half of the guaranteed decrease of Theorem~\ref{thm:haar} which implies an upper bound on the required number of repetitions $N$ and state copies $M$.

\begin{theorem}\textup{\textbf{(Typical copy complexity)}}\label{thm:copies_main}
    Let $\varrho=U\varrho_0U^\dagger$ and $H$ be as in Theorem~\ref{thm:haar}, and let
    \begin{equation}
        \Delta=\frac{\alpha\sqrt{\sigma_H}}{2\sqrt{\gamma(\kappa_H+3)}}
    \end{equation}
    be the guaranteed energy decrease of Theorem~\ref{thm:haar}. DB-ergotropy with the time-step $s= 1/2\sqrt{\gamma\sigma_H(\kappa_H+3)}$ extracts on average at least $\Delta/2$ in one step using $N$ product formula iterations and $M$ copies per DME call, with
    \begin{equation}
    \begin{split}
        N &= \left\lceil\frac{64\,\beta^2\sqrt{\sigma_H(\kappa_H+3)}}{\alpha \sqrt{\gamma}}\left(1+\beta\sqrt{\frac{\alpha}{2\gamma}}\right)^2\right\rceil\ , \\
        M &= \left\lceil\frac{48\,\|H\|_{\mathrm{op}}}{\alpha \sigma_H}\right\rceil\ ,
    \end{split}
    \end{equation}
    where $\beta=1+2\sqrt{\gamma}/(2\alpha\sigma_H^2(\kappa_H+3))^{1/4}$. The step consumes $n_{\mathrm{copies}}=2NM$ copies of $\varrho$.
\end{theorem}

\begin{figure}
    \centering
    \includegraphics[width=1.\linewidth]{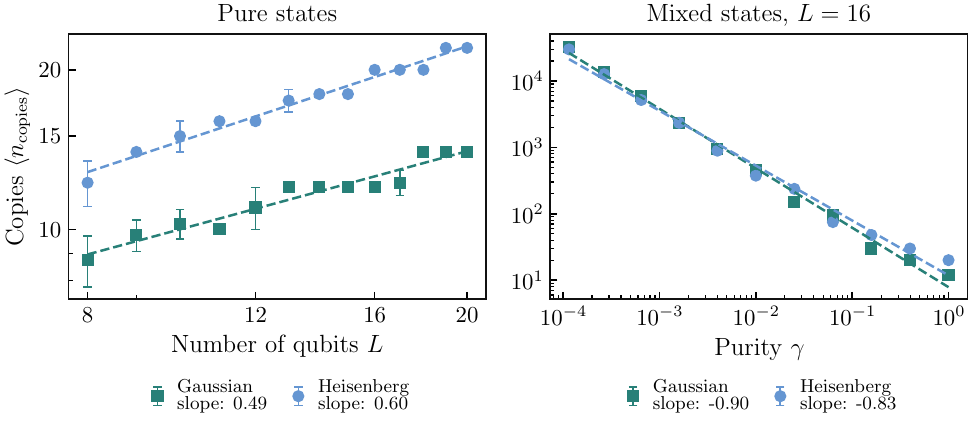}
    \caption{\textbf{Number of copies for one DB-ergotropy step.}
    We plot the mean number of copies $\langle n_{\mathrm{copies}}\rangle=2NM$ required for one step to extract at least $\Delta/2$, where $\Delta$ is the guaranteed decrease of Theorem~\ref{thm:haar} for two Hamiltonian models.
    (Left) Pure Haar-random states, as a function of the number of qubits $L$.
    (Right) Haar-random mixed states $\varrho=U\varrho_0U^\dagger$ with $\varrho_0=p\ket{0}\bra{0}+(1-p)\mathbb{I}/D$ at $L=16$, as a function of the purity $\gamma$.
    Each step uses the step size $s_*$ of Eq.~\eqref{eq:guarantee step}. $N$ was chosen as the smallest number of product formula iterations whose energy error is at most $\Delta/4$, and $M$ the smallest number of copies per DME call for which the full step has energy error at most $\Delta/2$.
    The power-law fits suggest that the number of copies grows close to $\sqrt{L}$, as predicted by Theorem~\ref{thm:copies_main}, while the dependence on purity is much weaker than the $\gamma^{-5/2}$ of the bound.}
    \label{fig:copies_scaling}
\end{figure}

Theorem~\ref{thm:copies_main} is our fourth main result about DB-ergotropy and the proof is in App.~\ref{App:copies restructured}. For bounded kurtosis and large $L$, $\Delta=\Theta(\sqrt{\gamma\sigma_H})$ and $\beta\to1$. The number of product formula iterations then grows as $N=\mathcal{O}(\sqrt{\sigma_H}/\gamma^{3/2})$, while the number of copies per DME call, $M=\mathcal{O}(\|H\|_{\mathrm{op}}/(\gamma\sigma_H))$, stays bounded for local Hamiltonians, where $\|H\|_{\mathrm{op}}=\mathcal{O}(L)$ and $\sigma_H=\Theta(L)$. Extracting $\Omega(\sqrt{\gamma L})$ work from a Haar-random state therefore requires
\begin{equation}
    n_{\mathrm{copies}}=\mathcal{O}\!\left(\frac{\sqrt{L}}{\gamma^{5/2}}\right)\label{eq n copies bound}
\end{equation}
copies. The resources thus grow with system size at the same rate as the extracted work. We note that the number of copies increases as the purity of the state decreases. This makes our method less effective for highly mixed states: not only do they hold less ergotropy on average~\cite{watanabe2026scalinglawasymptoticfreedom}, but extracting it also requires more resources. As the purity can be exponentially small, the number of copies can grow substantially for these states.

Fig.~\ref{fig:copies_scaling} shows that the average number of copies required to achieve half the energy decrease $\Delta/2$ as in Theorem~\ref{thm:copies_main} scales as $\mathcal{O}(\sqrt{L})$ with system size and as $\mathcal{O}(\gamma^{-1})$ with the purity. 
The former matches Eq.~\eqref{eq n copies bound} but the latter suggests that $\mathcal{O}(\gamma^{-5/2})$ in Eq.~\eqref{eq n copies bound} may be unnecessarily conservative. 
Overall, we find that our worst-case bounds can appear too pessimistic because the total number of copies is an order of magnitude smaller than suggested by the bounds in Theorem~\ref{thm:copies_main}. 
Indeed, in numerics both $N$ and $M$ scale as $\mathcal{O}(\gamma^{-1/2})$ which explains that the total number of copies should be effectively $\mathcal{O}(\gamma^{-1})$.

\begin{figure}
    \centering
    \includegraphics[width=0.6\linewidth]{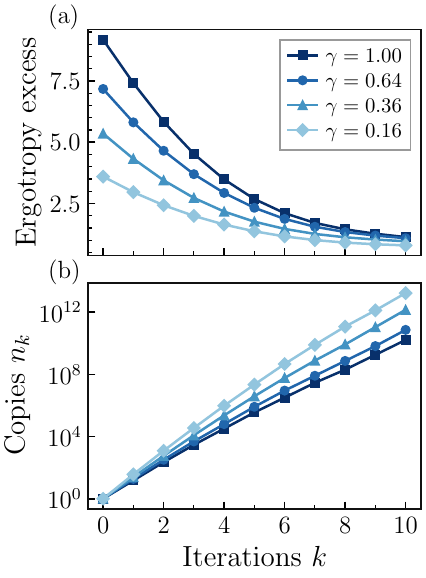}
    \caption{\textbf{Performance of DB-ergotropy for multiple steps.} We consider 10 iterations starting from a pure Haar-random state of size $L=10$. We change its purity by applying a depolarizing channel. (a) The ergotropy excess, corresponding to the difference in energy with respect to its optimal value, is shown to continuously decrease although the decrease becomes smaller due to the gradient reducing in magnitude. While the extraction is lesser for more mixed states, the rate of decrease is similar. (b) The number of copies is also shown, increasing exponentially due to the recursive structure of our method. As the purity decreases, the number of copies increases significantly due to requiring more resources per step.}
    \label{fig:multiple steps}
\end{figure}

While we do not present any analytical results for multiple iterations, Fig.~\ref{fig:multiple steps} illustrates the effectiveness of the method after multiple steps. We present the performance of the method for multiple iterations each using the adaptive time-step $s_*$ as in Eq.~\eqref{eq:guarantee step}. The energy consistently decreases at a similar rate for the different purities. The number of copies however scales exponentially due to the recursive structure of the method. Having very mixed states requires significantly more resources as we iterate, with orders of magnitude more copies than in the pure case. 

Numerically, the number of copies needed for a step to capture a fraction of the exact gain decreases together with the gradient norm $\|[\varrho_k, H]\|_{2}$, requiring fewer overall approximated operations near the optimum. A small gradient therefore never comes with an expensive step.

\textit{Relation to prior work.---}Parametrized circuits~\cite{Hoang_2024} and feedback approaches~\cite{joshi2025nmrprotocolblackboxergotropy}, similarly to DB-ergotropy, iterate towards passive states while circumventing  exact diagonalization. Other methods utilize copies of the state to estimate the amount of available ergotropy~\cite{Chakraborty_2025, arora2026computationalworkextractioncomplexity}, certify lower bounds on it from a limited set of measurements~\cite{pagliaro2026certifying}, or spend part of the copies on state estimation to apply the ergotropic unitary to the rest~\cite{guarnieri2026workextractionpartialinformation}. With even less information, observational ergotropy quantifies the work accessible through a fixed measurement~\cite{_afr_nek_2023, biswas2026informationcoherence}, and the work extractable by a fixed unitary can be bounded from the mean energy alone~\cite{canzio2025extractingenergyalmostunknown}.
However, barren plateaus~\cite{McClean_2018, Larocca_2025} and local minima~\cite{Anschuetz_2022, anschuetz2023criticalpointsquantumgenerative} for the former and  measuring commutators at each iteration for the latter make both approaches prone to stagnation, leaving low prospects for EWE in larger systems.
Experimental studies of work extraction from quantum batteries~\cite{campaioli2018quantumbatteriesreview, Bhattacharjee_2021, Quach_2023, ferraro2026opportunities} have focused on small quantum systems, e.g. NMR control of molecules~\cite{joshi2025nmrprotocolblackboxergotropy}, measurements of fluctuations in work distribution~\cite{Batalh_o_2014}, superconducting qubits~\cite{Hu_2022}, organic microcavities~\cite{Quach_2022}, single-ion heat engines~\cite{von_Lindenfels_2019, Van_Horne_2020}, and nitrogen-vacancy centers~\cite{Klatzow_2019}.

Double-bracket quantum algorithms~\cite{Gluza_2024} have mostly targeted pure states, for which the flow generated by $[\ket{\psi}\bra{\psi},H]$ reproduces imaginary-time evolution~\cite{gluza2026double, zander2025role, mcmahon2025equatingquantumimaginarytime, kolotouros2026quantumdoublebracketalgorithmimaginarytime}.
Closest to our work is Ref.~\cite{Schwartzman_2026}, which uses the same primitives (copies, real-time evolutions under $H$ and SWAP operations) to approximate imaginary-time evolution, likewise at a copy cost exponential in the number of steps. The key difference is that their construction relies on the state being pure. DB-ergotropy instead follows the double-bracket flow generated by $\varrho$ itself, which keeps the spectrum fixed and converges to the passive state.
The same flow with a weighted ensemble of orthonormal states as generator is used to prepare excited states~\cite{rahman2026doublebracketquantumalgorithmspreparing, saem2026simultaneouscomputationmultipleexcited}. There, the ensemble is classically specified enabling the convergence to a mixture of eigenstates. In DB-ergotropy we remain oblivious to the state relying only on copies of it with the passive state being the target.

\textit{Summary and outlook.---}DB-ergotropy is a double-bracket quantum algorithm for computing ergotropy and is characterized by four main results: \textit{i)} Each iteration is a Riemannian gradient step in the form of Brockett's double-bracket flow. \textit{ii)} It can be compiled from Hamiltonian evolutions and density-matrix exponentiation. \textit{iii)} A single step on Haar-random states has a guaranteed energy decrease $\Omega(\sqrt{\gamma\sigma_H})$ which scales as $\sqrt{L}$ for local Hamiltonians . \textit{iv)} DB-ergotropy achieves this energy decrease by using the number of copies which also scales as$\sqrt{L}$. 
The last two results are the subjects of Thms.~\ref{thm:haar} and ~\ref{thm:copies_main}.

Numerically, a handful of steps  substantially reduce the energy of the state. The first iterations provide the largest gains, which is convenient for near-term implementations. DB-ergotropy uses partial swaps and Hamiltonian evolutions which currently are available only on quantum computers~\cite{wada2025statetohamiltonianconversioncopies, kjaergaard2022} but in the future appropriate quantum control could facilitate DB-ergotropy applications in other quantum systems~\cite{odake2024,odake2025universalalgorithmtransforminghamiltonian}.

The ideal step $e^{s[\varrho,H]}$ is a unitary on the system and thus a genuine ergotropic work extraction operation. Its implementation via DME, however, acts on the consumed copies which blurs interpreting it as work extraction as opposed to studying the ergotropy value.
If all copies carry the same Hamiltonian $H$, the partial swaps commute with $H\otimes \mathbb{I}+\mathbb{I}\otimes H$, and the Hamiltonian evolutions conserve the energy. Thus, the implemented protocol conserves the total ergotropy. The energy lost by the target is deposited in the copies, and no net work is delivered to an external system. The implemented protocol is thus better understood as lowering the energy of one copy by increasing that of the others without changing the entropy of each of the states, the same energy-conserving mechanism by which Ref.~\cite{Schwartzman_2026} cools one copy while heating the others. 

Turning this redistribution into a work extraction protocol, for instance by also extracting the energy deposited in the copies or by storing them in systems with a different Hamiltonian, is an important direction for future work.
Alternatively, running the flow with the opposite sign of the step turns the energy decrease into an energy increase. This suggests a second use of DB-ergotropy, namely battery charging.  DB-ergotropy run in reverse can be seen as charging one battery by discharging the others.

Another open question is how DB-ergotropy performs when the copies are not exact, for instance due to noise in their preparation. We expect the protocol to be resilient, since slightly perturbed copies should still produce a step close to the gradient direction.
However, how much such imperfections affect the energy decrease could be specific to a given experimental system. Similarly, it remains open whether the $\sqrt{L}$ decrease per step is optimal among protocols restricted to copies, partial swaps and Hamiltonian evolutions.

We used Riemannian optimization to approach ergotropy and rather than reaching the exact value we showed that a pragmatic goal of obtaining intermediate work extraction values is feasible by DB-ergotropy.
It remains open whether a similar approach applies to other notions of work~\cite{Brand_o_2013, Horodecki_2013, Skrzypczyk_2014, Gallego_2016}.
However, these frameworks could be applied to analyze the operation of DB-ergotropy itself which channels energy between copies of the system.

DB-ergotropy, together with double-bracket algorithmic cooling~\cite{Alghadeer2026}, double-bracket quantum machine learning~\cite{srimahajariyapong2026autonomousquantummachinelearning}, state-dependent simulation of non-linear dynamics~\cite{ito2026quantumcomplexityancillafreeunitary} and oblivious Schmidt decomposition~\cite{Son_2025}, is part of a programmatic effort to craft double-bracket flows and state-to-Hamiltonian transformations into constructive protocols processing quantum information in thermodynamic applications. 
These protocols do not require measurements or parameter fine-tuning giving them a degree of autonomy in the presence of quantum coherence which hints at a prospect for using them as components of quantum devices.

\begin{acknowledgments}
We thank Nelly Ng, Prasanna Venkatesh, Jake Xuereb, Alexssandre de Oliveira, and Shantanav Chakraborty for sharing their expertise.
We were supported by the startup grant of the Nanyang Assistant Professorship by the Nanyang Technological University.
\end{acknowledgments}

\textit{AI usage disclosure.---}The main ideas, writing and proofs came from the authors and AI was used to \textit{assist} with checks and improvements.
In particular, Claude Opus 5.5 was able to decrease the number of copies from $\mathcal{O}(L^{3/2})$ to $\mathcal{O}(L^{1/2})$, better aligning with the numerical results. The authors reviewed and verified all suggestions and take full responsibility for the content of this work.

\bibliography{references}

\clearpage
\appendix
\onecolumngrid
\section*{APPENDIX}

\section{Studying the loss landscape}
\label{appx:landscape}

To begin, we are interested in solving the following minimization problem
\begin{equation}
    \mathcal{E}(\varrho) = \Tr (H\varrho) - \min_U \Tr(U\varrho U^\dagger H)\ ,
\end{equation}
that is finding the rotation that minimizes the mean energy, $\mathcal{L}(U)=\Tr(U\varrho U\ad H)$. Following Refs.~\cite{Sone_2021,hsieh2009topology}, 
any unitary can be written as $U = e^X$ with $X$ anti-Hermitian and the variation $\delta U$ is equal to $(\delta X) U$. Thus
\begin{equation}
    \begin{split}
    \delta \mathcal{L}(U) &= \delta \Tr(U\varrho U^\dagger H) \\
    &=\Tr \left((\delta U \varrho U^\dagger + U \varrho \delta U^\dagger) H\right) \\
    &= \Tr \left( (\delta X U \varrho U^\dagger  - U\varrho U^\dagger \delta X)H \right) \\
    &= \Tr\left(\delta X [U\varrho U^\dagger, H ] \right)\ .
    \label{eq:functional_var}
    \end{split}
\end{equation}

Setting the variation to 0 to find the stationary points, we get that $[U\varrho U^\dagger, H ] = 0$. The unitary that satisfies this is the one that rotates the basis of $\varrho$ to that of $H$. More precisely, if $\varrho = \sum_i p_i \ket{p_i}\bra{p_i}$ and
$H = \sum_i \lambda_i \ket{\lambda_i}\bra{\lambda_i}$, then 
\begin{equation}
    U = \sum_i \ket{\lambda_i}\bra{p_i}\ ,
\end{equation}
and
\begin{equation}
    \begin{split}
        [U\varrho U^\dagger, H ] &=\left[\sum_{ijk} p_j \ket{\lambda_i}\bra{p_i}p_j\rangle\bra{p_j} p_k\rangle\bra{\lambda_k}, \sum_l \lambda_l\ket{\lambda_l}\bra{\lambda_l}\right] \\
        &= \left[ \sum_{ijk}p_j \delta_{ij}\delta_{jk}\ket{\lambda_i}\bra{\lambda_k},\sum_l\lambda_l\ket{\lambda_l}\bra{\lambda_l}\right] \\
        &=\sum_{i,l} p_i \lambda_l\left[\ket{\lambda_i}\bra{\lambda_i}, \ket{\lambda_l}\bra{\lambda_l}\right] \\
        &= 0\ .
    \end{split}
\end{equation}

This type of unitary produces a stationary point of the loss function but does not necessarily give the global minimum. There is indeed a choice of which basis element of $\varrho$ is associated to a given basis element of $H$. Let us now assume that the basis of $H$ is arranged in ascending order ($\lambda_1 \leq \lambda_2 \leq \ldots$). We are looking for the permutation $\pi(i)$ such that $U = \sum_i \ket{\lambda_i}\bra{p_{\pi(i)}}$ minimizes $\Tr(U\varrho U^\dagger H)$ with the value of
\begin{equation}
    \Tr(U\varrho U^\dagger H) = \sum_i p_{\pi(i)} \lambda_i\ .
\end{equation}

The ergotropy is then
\begin{equation}
\begin{split}
        \mathcal{E}(\varrho) &= \Tr(\varrho H) -\min_U\Tr(U\varrho U^\dagger H) \\
        &= \sum_{ij} p_i\lambda_j |\braket{p_i|\lambda_j}|^2 - \sum_i p_i \lambda_i\ .
\end{split}
\label{eq:ergotropy_full}
\end{equation}

\subsubsection{Stationary points}
We recall that we are considering the following cost function $\mathcal{L}(U)=\Tr(HU\varrho U^\dagger)$ and optimizing it for all unitaries. From Eq.~\eqref{eq:functional_var}, the stationary points are those such that $[U\varrho U^\dagger, H] = 0$, which gives
\begin{equation}
    U = \sum_i\ket{\lambda_i}\bra{p_{\pi(i)}}\ ,
\end{equation}
where $\{\ket{\lambda_i}\},\{\ket{p_i}\}$ are the eigenvectors of $H$ and $\varrho$ respectively, and $\pi(\cdot)$ is any permutation. If $D$ is the dimension of the system, then there are $D!$ stationary points. As $D$ scales exponentially with system size, the loss landscape will be riddled with stationary points. In order to see how prone the gradient is to getting stuck, we need to study the curvature around these stationary points. This is done through the Hessian.

\subsubsection{Hessian of the loss}\label{App:hessian}
Let us parametrize $U$ as $e^{sA}$ with $A$ anti-Hermitian, and consider the second derivative of our loss function
\begin{equation}
    \frac{\partial^2 f(s)}{\partial s^2} = \frac{\partial}{\partial s} \Tr ( H[A, U\varrho U^\dagger]) = \Tr(H[A,[A, U\varrho U^\dagger]])\ .
\end{equation}
We now evaluate this function at $s=0$ and at any of the stationary points 
\begin{equation}
\begin{split}
        \frac{\partial^2 f(s)}{\partial s^2}\bigr|_{s=0} &=\Tr(H[A,[A, U\varrho U^\dagger]])\bigr|_{s=0}\\
        &=\Tr(H[A,[A, \varrho ]]) \\
        &=\Tr(HA^2\varrho + H\varrho A^2 - 2HA\varrho A) \\
        &= 2\Tr(H\varrho A^2 -HA\varrho A)\ ,
\end{split}
\end{equation}
where in the last line we used the fact that $H$ and $\varrho$ commute. Expanding in the energy eigenbasis, and recalling that $A_{j,i} = -A_{i,j}^*$ due to its anti-Hermitianity, we obtain
\begin{equation}
\begin{split}
        2\Tr(H\varrho A^2 -HA\varrho A) &= 2\sum_{i,j} \lambda_i (p_j-p_i)|A_{i,j}|^2\\
        & = 2\sum_{i < j} (\lambda_i-\lambda_j)(p_j-p_i)|A_{i,j}|^2\ .
\end{split}
\end{equation}
One can see that the curvature along a direction at the stationary point depends directly on the ordering of the eigenvalues of $H$ and $\varrho$. If the spectrum of $H$ is in ascending order and that of $\varrho$ is in descending order then each term in the sum will be positive, hence a minimum of the loss function. On the contrary, if the two spectra are ordered in the same way, every term is negative, indicating a maximum. The saddle points will be very flat when the curvature is very close to 0. These scenarios happen when the all the terms of the sum are close to 0 translating to either $\lambda_i \approx \lambda_j$ or $p_i \approx p_j$ $\forall$ $i,j$. In other words, the spectrum is very degenerate or the state is very mixed.

\section{Lower bound on work extraction}\label{app:lower bound work extraction}
In this part, we derive a lower bound on the amount of energy that can be extracted using an exact Riemannian gradient step. To that end, we first derive a step $s_*$ that guarantees decrease. We then bound the energy difference between the initial and evolved state. Finally, we consider typical states in order to determine the expected amount of energy that can be extracted in general.

\subsection{Guaranteed step-size} \label{App:guarantee step} 
We consider a Riemannian updated state $\varrho(s) = e^{sW}\varrho e^{-sW}$, with $W = [\varrho,H]$, and its energy $E(s)=\Tr(H\varrho(s))$. We want to find a condition on the time step such that $E(s)-E(0) <0$ that is a condition that lowers the energy. Because of the gradient properties any positive $s$ that is sufficiently small is able to decrease the energy, yet the resulting energy difference might not be consequential enough, giving rise to a slow convergence.

To start we can consider a Taylor expansion of $E(s)$ with a Lagrange remainder
\begin{equation}
    E(s) \leq E(0) +s\partial_s E(0)+\frac{s^2}{2}\sup_{t\in[0,s]} \partial_s^2E(t)\ .
\end{equation}
The derivatives are
\begin{equation}
\begin{split}
        \partial_sE(0)& = \Tr(H\partial_s\varrho(0)) = \Tr(H[W,\varrho(0)]) \\
        &=\Tr(W[\varrho(0),H]) = \Tr(W^2) =-\Tr(W^\dagger W)\\
        &=-\|W\|^2_{2}\ ,
\end{split}
\end{equation}
and 
\begin{equation}
\begin{split}
        \partial_s^2 E(s) &= \Tr(H[W,[W,\varrho(s)]])\\
        &= \Tr([H,W][W,\varrho(s)])\, \\
        &\leq \|[H,W]\|_{2} \cdot \|[W,\varrho(s)]\|_{2}\\
        &\leq 2\|[H,W]\|_{2} \cdot\|W\|_{2} \cdot\|\varrho(s)\|_{2} \\
        &= 2\sqrt{\gamma} \|[H,W]\|_{2} \cdot \|W\|_{2}\ .
\end{split}
\end{equation}
 Then, we can express the energy difference as
 \begin{equation}
 \label{eq:appx-bound-exact-energy-diff}
     E(s)-E(0) \leq -s\|W\|^2_{2} +s^2\sqrt{\gamma} \|[H,W]\|_{2}\cdot \|W\|_{2}\ .
 \end{equation}
 We can then find the minimum of this bound by differentiating it and setting it to 0. This enables us to find the step-size minimizing the bound
 \begin{equation}
     s_* = \frac{\|W\|_{2}}{2\sqrt{\gamma}\|[H,W]\|_{2}}\ ,
 \end{equation}
 thus making the energy decrease
 \begin{equation}
 \begin{split}
          E(s_*)-E(0) &\leq -\frac{\|W\|^3_{2}}{4\sqrt{\gamma}\|[H,W]\|_2} \\
          &=-\frac{\|[\varrho,H]\|^3_{2}}{4\sqrt{\gamma}\|[H,[H,\varrho]]\|_{2}}\ .
          \label{eq:guarantee energy decrease}
 \end{split}
 \end{equation}
 The negativity of this expression implies that the energy decreases from its initial value. Around a stationary point, where $[\varrho,H] = 0$, the expression is ill-defined as no decrease should be possible. We can nonetheless study its behavior as $\|W\|_{2} \rightarrow 0$. In the eigenbasis of $H$, the entries of $W$ are $W_{ij}=\varrho_{ij}(\lambda_j-\lambda_i)$, so $W_{ij}=0$ whenever $\lambda_i=\lambda_j$, and those of $[H,W]$ are $(\lambda_i-\lambda_j)W_{ij}$. Denoting by $\delta_{\min}=\min_{\lambda_i\neq\lambda_j}|\lambda_i-\lambda_j|$ the smallest non-zero gap of $H$, we thus have
 \begin{equation}
     \delta_{\min}\|W\|_{2}\leq\|[H,W]\|_{2}\leq 2\|H\|_{\mathrm{op}}\|W\|_{2}\ ,
 \end{equation}
 where the upper bound follows from $\|[A,B]\|_{2} \leq 2\|A\|_{\mathrm{op}}\|B\|_{2}$. The guaranteed decrease is therefore sandwiched as
 \begin{equation}
     \frac{\|W\|^2_{2}}{8\sqrt{\gamma}\|H\|_{\mathrm{op}}}\leq\frac{\|W\|^3_{2}}{4\sqrt{\gamma}\|[H,W]\|_2}\leq\frac{\|W\|^2_{2}}{4\sqrt{\gamma}\,\delta_{\min}}\ ,
 \end{equation}
 so it vanishes quadratically as $\|W\|_{2}\rightarrow0$, consistently with the absence of decrease at stationary points.

 \subsection{Haar Analysis (Proof of Theorem~\ref{thm:haar})}
 \label{App:energy haar} 
 
 In this section, we will work through the average of the expectation value over the Haar distribution. In particular, we interest ourselves in a quantum $2$-design state whose first and second moment coincide with the Haar distribution~\cite{Mele_2024}.

\begin{prop}
\label{prop:state-2-design}
    Let $\nu$ be a quantum state $2$-design with purity $\gamma$ and $\mathcal{D}$ be a unitary $2$-design. Both are in the Hilbert space of dimension $D$, then 
    \begin{equation}
        \begin{split}
            \mathbb{E}_{\varrho\sim \nu}[\varrho]&=\mathbb{E}_{U\sim \mathcal{D}} [U\varrho_0 U^\dagger] = \frac{\mathbb{I}}{D}\ ,\\
            \mathbb{E}_{\varrho\sim \nu}[\varrho^2]&=\mathbb{E}_{U\sim \mathcal{D}} [U\varrho_0^2 U^\dagger] = \frac{\gamma }{D}\mathbb{I}\ ,\\
        \mathbb{E}_{\varrho\sim \nu}[\varrho^{\otimes2}]&=\mathbb{E}_{U \sim \mathcal{D}} [U^{\otimes 2}\varrho_0^{\otimes2} U^{\dagger \otimes 2}]= c_1\mathbb{I} +c_2\text{SWAP},
        \end{split}
    \end{equation}
    for any density matrix $\varrho_0$ with purity $\Tr(\varrho_0^2)=\gamma$, $c_1=\frac{D-\gamma}{D(D^2-1)}$, and $c_2=\frac{D\gamma-1}{D(D^2-1)}$.
\end{prop}

Therefore, we arrive at the following lemma for the analysis 
\begin{lemma}
\label{lemma:appx-haar-eval}
    Let $\nu$ be a quantum $2$-design on the Hilbert space of dimension $D$ with purity $\gamma$. We have 
    \begin{equation}
        \mathbb{E}_{\varrho\sim \nu}\Tr(\varrho A \varrho B) = c_1\Tr(A B) + c_2 \Tr(A)\Tr(B)\ ,
    \end{equation}
    where $c_1=\frac{D-\gamma}{D(D^2-1)}$ and $c_2=\frac{D\gamma-1}{D(D^2-1)}$.
\end{lemma}
\begin{proof}
    Using the SWAP trick, we have
    \begin{equation}
        \Tr(\varrho A\varrho B) = \Tr(\varrho^{\otimes 2} (A\otimes B)\text{SWAP})\ .
    \end{equation}
    Therefore, Proposition~\ref{prop:state-2-design} gives
    \begin{equation}
    \begin{split}
        \mathbb{E}_{\varrho\sim \nu}\Tr(\varrho A\varrho B) &=   \Tr(\mathbb{E}_{\varrho\sim \nu}[\varrho^{\otimes2}](A\otimes B)\text{SWAP}) \\ 
        &=c_1\Tr((A\otimes B)\text{SWAP}) +c_2 \Tr(A\otimes B)\\ 
        &=c_1 \Tr(AB)+c_2 \Tr(A)\Tr(B) \ .
    \end{split}
    \end{equation}
\end{proof}

Now, we revisit the bound on the guaranteed work extraction formulation from our algorithm. For the step-size
\begin{equation}
    s_* =\frac{\|W\|_{2}}{2\sqrt{\gamma}\|[H,W]\|_{2}}\ ,
\end{equation}
the energy extraction from the Riemannian-updated state is bounded by 
\begin{equation}
    E(s_*)-E(0) \leq -\frac{\|W\|_{2}^3}{4\sqrt{\gamma}\|[H,W]\|_{2}}\ .
\end{equation}
We consider the expectation value of this decrease for a state evolved through a Haar unitary, giving the following theorem
\begin{theorem}
    \textup{\textbf{(Energy decrease for Haar-random states).}}\label{thm:appx-haar}
    Let $\varrho = U\varrho_0U^\dagger$ with $U\sim\mathrm{Haar}$ and $\gamma=\Tr(\varrho_0^2)$, and let $H$ be a Hamiltonian on a $D$-dimensional Hilbert space whose spectrum has variance $\sigma_H = \frac{1}{D}\Tr(H^2)-\frac{1}{D^2}\Tr(H)^2$ and kurtosis $\kappa_H$. Evolving the state with a given time-step $s_*$ as in Eq.~\eqref{eq:guarantee step}, the expected energy decrease is lower bounded by
    \begin{equation}
        \begin{split}
        &\mathbb{E}_{U\sim\mathrm{Haar}}\left[E(0)-E(s_*)\right] \geq \frac{\alpha \sqrt{\sigma_H}}{2\sqrt{\gamma(\kappa_H+3)}}\ ,
        \end{split}
    \end{equation}
    where $\alpha = \frac{D(D\gamma-1)}{D^2-1}$. In the limit $D\to\infty$, the previous bound simplifies to
    \begin{equation}
        \mathbb{E}_{U\sim\mathrm{Haar}}\left[E(0)-E(s_*)\right] \geq \frac{\sqrt{\gamma\sigma_H}}{2\sqrt{\kappa_H+3}}\ .
    \end{equation}
\end{theorem}
\begin{proof}

We begin by expanding the norm of the commutator
\begin{equation}
\label{eq:appx_evaluate_norm_W}
\begin{split}
    \|W\|^2_{2} &= \Tr([\varrho,H]^\dagger[\varrho,H])\\
    &= - \Tr([\varrho,H]^2)\\
    &= 2(\Tr(H^2 \varrho^2)-\Tr(\varrho H \varrho  H))\ . \\
\end{split}
\end{equation}

From Proposition~\ref{prop:state-2-design} and Lemma~\ref{lemma:appx-haar-eval}, we can compute the expectation value for the commutator
\begin{equation}
\begin{split}
    \mathbb{E}_{U\sim \mathrm{Haar}} [\Tr(\varrho H\varrho H)] 
    &= \frac{(D-\gamma)\Tr(H^2)+(D\gamma-1)\Tr(H)^2}{D(D^2-1)}\ ,  \\ 
    \mathbb{E}_{U\sim \mathrm{Haar}} [\Tr(\varrho^2 H^2)] &=\frac{\gamma \Tr(H^2)}{D}\ .
\end{split}
\end{equation}
Thus,
\begin{equation}
\begin{split}
     \mathbb{E}_{U\sim \mathrm{Haar}}[\|W\|_{2}^2] &= 2\left(\frac{\gamma \Tr(H^2)}{D}-\frac{(D-\gamma)\Tr(H^2)+(D\gamma-1)\Tr(H)^2}{D(D^2-1)}\right)\\
     &=2 \frac{\left(\gamma(D^2-1)-(D-\gamma)\right)\Tr(H^2)-(D\gamma-1)\Tr(H)^2}{D(D^2-1)} \\
     &= \frac{2(D\gamma-1)}{D(D^2-1)}(D\Tr(H^2)-\Tr(H)^2)\ .
\end{split}
\end{equation}
Let us denote the spectral variance of $H$ over the maximally mixed state $\sigma_H = \frac{1}{D}\sum_{k}^D \lambda_k^2 -\left(\frac{1}{D}\sum_{k}^D \lambda_k\right)^2 = \frac{1}{D^2}(D\Tr(H^2)-\Tr(H)^2)$. Then,
\begin{equation}
\label{eq:haar-value-2norm-W}
     \mathbb{E}_{U\sim \mathrm{Haar}}[\|W\|_{2}^2] = \frac{2D(D\gamma-1)}{D^2-1}\sigma_H\ .
\end{equation}

We continue by calculating the expectation of $\|[H,W]\|_{2}$. To that end, let us first expand the commutator
\begin{equation}
    \begin{split}
        [H,[H,\varrho]] = [H,H\varrho-\varrho H] = H^2\varrho+\varrho H^2-2H\varrho H\ .
    \end{split}
\end{equation}
Then, the Hilbert--Schmidt norm is given by
\begin{equation}
    \begin{split}
        \|[H,[H,\varrho]]\|_{2}^2 &= \Tr([H,[H,\varrho]]^\dagger[H,[H,\varrho]]) \\
        &= \Tr([H,[H,\varrho]]^2) \\
        &=2\left(\Tr(H^4\varrho^2)+3\Tr(H^2\varrho H^2\varrho)-4\Tr(H^3\varrho H\varrho)\right)\ .
    \end{split}
\end{equation}
We take the expectation over Haar-random states for each entry using Proposition~\ref{prop:state-2-design} and Lemma~\ref{lemma:appx-haar-eval} to arrive at
\begin{equation}
\begin{split}
    \mathbb{E}_{U\sim \mathrm{Haar}} [\Tr(H^4\varrho^2)] &= \frac{\gamma\Tr(H^4)}{D}\ ,\\ 
    \mathbb{E}_{U\sim \mathrm{Haar}} [\Tr(H^2\varrho H^2\varrho)] &= \frac{(D-\gamma)\Tr(H^4)+(D\gamma-1)\Tr(H^2)^2}{D(D^2-1)}\ , \\ 
    \mathbb{E}_{U\sim \mathrm{Haar}} [\Tr(H^3\varrho H\varrho)] &= \frac{(D-\gamma)\Tr(H^4)+(D\gamma-1)\Tr(H^3)\Tr(H)}{D(D^2-1)}\ .
\end{split}
\end{equation}

We thus add all the expectations together
\begin{equation}
    \begin{split}
        \mathbb{E}_{U\sim \rm Haar}\|[H,[H,\varrho]]\|_{2}^2=&2\mathbb{E}_{U\sim \mathrm{Haar}}[\Tr(H^4\varrho^2)+3\Tr(H^2\varrho H^2\varrho)-4\Tr(H^3\varrho H\varrho)]\\
        =& 2\frac{\left(\gamma(D^2-1)-(D-\gamma)\right)\Tr(H^4)+(D\gamma-1)(3\Tr(H^2)^2-4\Tr(H^3)\Tr(H))}{D(D^2-1)}\\
        =&2\frac{(D\gamma-1)}{D(D^2-1)}\left(D\Tr(H^4)+3\Tr(H^2)^2-4\Tr(H^3)\Tr(H)\right)\ .
    \end{split}
\end{equation}
We can identify the sum of traces as a particular sum of moments of the spectrum of $H$. Indeed,
\begin{equation}
    D\Tr(H^4)+3\Tr(H^2)^2-4\Tr(H^3)\Tr(H) = D^2(\mu_4+3\sigma_H^2) = D^2\sigma_H^2(\kappa_H+3)\ ,
\end{equation}
where we identify the fourth moment $\mu_4 =\frac{1}{D}\Tr([H-\Tr(H)/D]^4)$ and the spectral kurtosis  $\frac{\mu_4}{\sigma_H^2} = \kappa_H$. This gives as expectation
\begin{equation}
\label{eq:appx-haar-[H,W]}
     \mathbb{E}_{U\sim \rm Haar}\|[H,[H,\varrho]]\|_{2}^2=2\frac{D(D\gamma-1)}{D^2-1}\sigma_H^2(\kappa_H+3)\ .
\end{equation}

Having completed these intermediary calculations we next turn our attention to the energy difference in Eq.~\eqref{eq:guarantee energy decrease}.
We have 
\begin{equation}
    \mathbb{E}_{\varrho\sim \nu}[E(0)-E(s_*)]\geq\mathbb{E}_{\varrho\sim \nu}\left[\frac{\|W\|_2^3}{4\sqrt{\gamma} \|[H,W]\|_2}\right]\ .
\end{equation}
For $X=\|W\|_2^2>0$ and $Y=\|[H,W]\|_2^2>0$, Hölder's inequality results in 
\begin{equation}
    \mathbb{E}[X]=\mathbb{E}\left[\left(\frac{X^{3/2}}{Y^{1/2}}\right)^{2/3}Y^{1/3}\right]\leq \left(\mathbb{E}\left[\frac{X^{3/2}}{Y^{1/2}}\right]\right)^{2/3}\left(\mathbb{E}[Y]\right)^{1/3}\ .
\end{equation}
Consequently, we have
\begin{equation}
    \mathbb{E}\left[\frac{X^{3/2}}{Y^{1/2}}\right]\geq \frac{\mathbb{E}[X]^{3/2}}{\mathbb{E}[Y]^{1/2}}\ ,
\end{equation}
where adapted to our case
\begin{equation}
    \mathbb{E}_{\varrho\sim \nu}[E(0)-E(s_*)]\geq\frac{(\mathbb{E}_{\varrho\sim \nu}\|W\|_2^2)^{3/2}}{4\sqrt{\gamma} (\mathbb{E}_{\varrho\sim \nu}\|[H,W]\|^2_2)^{1/2}}\ .
\end{equation}
Note that we always work with $\|\cdot\|_2^2$ because they are polynomial of degree $2$ in $U$ and $U\ad$, allowing us to state all the results for any quantum state or unitary $2$-designs. From
\begin{align}
    \mathbb{E}_{\varrho\sim \nu}\|W\|_2^2 &= 2\alpha \sigma_H  &(\text{from Eq.~\eqref{eq:haar-value-2norm-W}})\ ,\\ 
    \mathbb{E}_{\varrho\sim\nu}\|[H,W]\|_2^2 &= 2\alpha \sigma_H^2 (\kappa_H +3) &(\text{from Eq.~\eqref{eq:appx-haar-[H,W]}})\ ,
\end{align}
where $\alpha=\frac{D(D\gamma-1)}{D^2-1}   = \gamma - \frac{1}{D} + \frac{\gamma}{D^2} - \frac{1}{D^3} + \frac{\gamma}{D^4} - \frac{1}{D^5} + \mathcal{O}\!\left(D^{-6}\right)\geq \gamma -1/D $, we arrive at 
\begin{equation}
    \mathbb{E}_{\varrho\sim \nu}[E(0)-E(s_*)] \geq   \frac{\alpha \sqrt{\sigma_H}}{2\sqrt{\gamma (\kappa_H+3)}}\geq \frac{ \sqrt{\gamma\sigma_H}}{2\sqrt{\kappa_H+3}}-\frac{\sqrt{\sigma_H}}{2D\sqrt{\gamma(\kappa_H+3)}}\ .
\end{equation}
\end{proof}
\section{Statistical moments for local Hamiltonians}\label{App:local moments}
From the previous section, we found that the lower bound of the energy decrease depends on the spectral variance $\sigma_H$, and on its kurtosis $\kappa_H$. We expand further these terms by considering Hamiltonians of the form $H = \sum_i^{N_P} c_iP_i$, where the coefficients $c_i\in\mathbb{R}$ and $P_i$ are $N_P$ distinct non-identity Pauli strings on $L$ qubits, so that $D=2^L$.
Since the Paulis are traceless, the Hamiltonian is also  traceless
\begin{equation}
    \Tr(H) = \sum_i^{N_P}c_i \Tr(P_i) = 0\ .
\end{equation}
Therefore, the spectral variance is straightforward to calculate
\begin{equation}
    \begin{split}
        \sigma_H &= \frac{\Tr(H^2)}{D} - \frac{\Tr(H)^2}{D^2} \\
        &=\sum_{i}^{N_P}\sum_j^{N_P}c_ic_j\frac{\Tr(P_iP_j)}{D} \\
        &= \sum_{i}^{N_P}\sum_j^{N_P}c_ic_j \delta_{ij}\frac{\Tr(\mathbb{I})}{D} \\
        &=\sum_i^{N_P}c_i^2\ ,
    \end{split}
\end{equation}
where we used the fact that the Paulis are orthogonal.

\subsection{Kurtosis}
Since $\Tr(H)=0$, the fourth central moment is simply $\mu_4=\Tr(H^4)/D$. We begin by rewriting $H^2$. Because two Pauli strings either commute or anti-commute, the anticommuting pairs $P_i$ and $P_j$ cancel as $c_ic_j(P_iP_j+P_jP_i)=0$, so only commuting pairs remain
\begin{equation}
\begin{split}
    H^2 &= \sum_{i}^{N_P}\sum_j^{N_P}c_ic_jP_iP_j \\
    &= \sum_{i}^{N_P}c_i^2P_i^2 + \sum_{\substack{i\neq j \\ \{P_i,P_j\}= 0}}c_ic_jP_iP_j  +
    \sum_{\substack{i\neq j \\ [P_i,P_j]= 0}}c_ic_jP_iP_j \\
    &=\sum_{i}^{N_P}c_i^2\mathbb{I} + \sum_{\substack{i\neq j \\ [P_i,P_j]= 0}}c_ic_jP_iP_j\\
    &= \sigma_H \mathbb{I} + \sum_{\substack{i\neq j \\ [P_i,P_j]= 0}}c_ic_jP_iP_j\ .
\end{split}
\end{equation}
Letting $K= \sum_{\substack{i\neq j \\ [P_i,P_j]= 0}}c_ic_jP_iP_j$, we square the previous expression and take the trace
\begin{equation}
\begin{split}
        \Tr(H^4) &= \Tr\left((\sigma_H\mathbb{I} + K)^2\right) \\
        &= \sigma_H^2\Tr(\mathbb{I})+2\sigma_H\Tr(K)+\Tr(K^2) \\
        &= D\sigma_H^2+\Tr(K^2)\ ,
\end{split}
\end{equation}
where $\Tr(K) = 0$, since for $i\neq j$ the product $P_iP_j$ is proportional to a non-identity Pauli string. The kurtosis is then
\begin{equation}
\label{eq:appx-kurtosis-K}
    \kappa_H = \frac{\mu_4}{\sigma_H^2}= 1 + \frac{\Tr(K^2)}{D\sigma_H^2}\ .
\end{equation}
As $\Tr(K^2)\geq0$, this also shows that $\kappa_H\geq 1$.

Now we consider an upper bound of $\Tr(K^2)$. For a commuting pair, $P_iP_j = s_{ij}Q$, where $Q$ is a non-identity Pauli string and $s_{ij} =\pm 1$. We can rewrite the sum in terms of the resulting $Q$s
\begin{equation}
    K = \sum_{\substack{i\neq j \\ [P_i,P_j]= 0}}c_ic_jP_iP_j = \sum_Q\left(\sum_{P_iP_j = s_{ij}Q}s_{ij}c_ic_j\right)Q =\sum_Q c_Q Q\ ,
\end{equation}
where the inner sum runs over the ordered pairs $(i,j)$ of the sum defining $K$. Since distinct Pauli strings are orthogonal, this directly implies that $\Tr(K^2) =D\sum_Q c_Q^2$. Let us define $m_Q$ the number of ordered pairs in the sum such that $P_iP_j =s_{ij}Q$. Using the Cauchy--Schwarz inequality,
\begin{equation}
\begin{split}
    c_Q^2 &= \left(\sum_{P_iP_j = s_{ij}Q}s_{ij}c_ic_j\right)^2 \\ &\leq \left(\sum_{P_iP_j={s_{ij}Q}}1\right)\left(\sum_{P_iP_j = s_{ij}Q}s_{ij}^2c_i^2c_j^2\right) \\ &= m_Q\sum_{P_iP_j = s_{ij}Q}c_i^2c_j^2\ .
\end{split}
\end{equation}
Setting $m= \max_Q m_Q$
\begin{equation}
\begin{split}
    \sum_Q c_Q^2 &\leq \sum_Qm_Q \sum_{P_iP_j = s_{ij}Q}c_i^2c_j^2 \\
    &\leq m\sum_Q\sum_{P_iP_j=s_{ij}Q}c_i^2c_j^2 \\&=m \sum_{\substack{i\neq j \\ [P_i,P_j]= 0}}c_i^2c_j^2\\
    &\leq m\sum_{i\neq j}c_i^2c_j^2\ .
\end{split}
\end{equation}
Finally, using that $\sum_{i\neq j} c_i^2c_j^2 =\sum_{ij} c_i^2c_j^2  -\sum_{i} c_i^4 = \sigma_H^2 -\sum_ic_i^4$, we can bound the kurtosis
\begin{equation}
\label{eq:appx-kurtosis-m}
    \kappa_H \leq 1+\frac{m(\sigma_H^2-\sum_i c_i^4)}{\sigma_H^2} \leq 1+m\ .
\end{equation}
Note that $m\geq2$ whenever $K\neq0$, since the pairs $(i,j)$ and $(j,i)$ always give the same $Q$.

\subsection{Local Hamiltonians}
The previous upper bound depends on $m$, which is the maximal number of Pauli pairs in the Hamiltonian that give rise to a given $Q$. Thus, it depends on the form of the Hamiltonian. We bound further by assuming  that we have a local Hamiltonian such that, for every site, there are at most $g$ Pauli strings that act on it non-trivially, with $g$ independent of $L$. 

\begin{prop}\textup{\textbf{(Size-independent kurtosis).}}\label{prop:appx-kurtosis-local}
    Let $H=\sum_{i=1}^{N_P}c_iP_i$ with distinct, non-identity Pauli strings $P_i$, such that every qubit is acted on non-trivially by at most $g$ of the $P_i$. Then
    \begin{equation}
        1\leq\kappa_H\leq 1+2g\ ,
    \end{equation}
    independently of the number of qubits $L$.
\end{prop}
\begin{proof}
    The lower bound follows from Eq.~\eqref{eq:appx-kurtosis-K}. For the upper bound, we note that $m\leq 2g$. Indeed, as $Q$ is not the identity, there is a qubit $q$ on which $Q$ acts non-trivially. Since $P_iP_j=s_{ij}Q$, at least one of $P_i$ and $P_j$ acts non-trivially on $q$, otherwise their product would act as the identity on $q$. Because the Pauli strings of $H$ are distinct, there are at most $g$ choices for $P_i$ by fixing $P_j\propto P_iQ$. The same holds if $P_j$ acts on $q$. Hence $m_Q\leq 2g$ for every $Q$. Therefore, we insert $m\leq 2g$ into Eq.~\eqref{eq:appx-kurtosis-m} to arrive at the upper bound $\kappa_H\leq 1+2g$.
\end{proof}
This bound requires no assumption on the range of the terms or on the magnitude of the couplings. However, it is not tight for chains with couplings of comparable magnitude. In those cases, the distribution approaches a Gaussian~\cite{Hartmann_2004,Keating_2015} as the system size increases. The kurtosis thus approaches 3, its value for a Gaussian distribution.

\subsection{Energy decrease}
Inserting Proposition~\ref{prop:appx-kurtosis-local} into Theorem~\ref{thm:appx-haar}, a Hamiltonian as in Proposition~\ref{prop:appx-kurtosis-local} satisfies
\begin{equation}
\label{eq:appx-local-energy}
    \mathbb{E}_{\varrho\sim\nu}\left[E(0)-E(s_*)\right]\geq \frac{\alpha\sqrt{\sigma_H}}{2\sqrt{\gamma\left(4+2g\right)}}\ .
\end{equation}
If $N_P=\Theta(L)$ and the couplings are bounded away from zero and infinity, $\sigma_H=\sum_ic_i^2=\Theta(L)$, and the expected energy decrease of a single step scales as $\Omega(\sqrt{\gamma L})$ for large $D$ at fixed purity $\gamma$, as claimed in the main text.

\section{Number of copies}\label{App:copies restructured}

In this section, we determine how many copies of an unknown, possibly mixed, state $\varrho$ are needed to implement one DB-ergotropy step such that the implemented step still extracts a guaranteed amount of work. The exact step $\varrho(s)=e^{s[\varrho,H]}\varrho e^{-s[\varrho,H]}$ is approximated in two ways: 
\begin{enumerate}
    \item The commutator exponential is replaced by $N$ product formula iterations, 
    \item Each evolution generated by $\varrho$ is replaced by density-matrix exponentiation (DME) using $M$ copies of $\varrho$.
\end{enumerate}
We bound the energy error that these two approximations introduce. The bound is expressed through the distance between the exact and the approximate channels, multiplied by the energy dispersion of the states they produce. We first bound each of these ingredients for an arbitrary state, and then evaluate them for Haar-random states.

\subsection{Digression on channel notation}
 We describe the evolutions through channels because the DME approximation is not a unitary process. Let $t\in\mathbb{R}$. We define
\begin{itemize}
    \item $\mathcal{H}_t(\sigma)=e^{-itH}\sigma e^{itH}$, the Hamiltonian evolution;
    \item $\mathcal{R}^\varrho_t(\sigma)=e^{-it\varrho}\sigma e^{it\varrho}$, the exact evolution generated by $\varrho$;
    \item $\mathcal{D}^\varrho_t(\sigma)$, an approximation of $\mathcal{R}^\varrho_t$ through DME, specified in Appendix~\ref{App:DME_error}.
\end{itemize}
From these, we build the channels describing one gradient step,
\begin{itemize}
    \item $\mathcal{U}_\text{DBI}(\sigma)=U_\text{DBI}\,\sigma\, U_\text{DBI}^\dagger$ with $U_\text{DBI}=e^{sW}$ and $W=[\varrho,H]$, the exact double-bracket step.
    \item $\mathcal{U}_\text{PF}=\mathcal{H}_{-t}\circ\mathcal{R}^\varrho_{-t}\circ\mathcal{H}_{t}\circ\mathcal{R}^\varrho_{t}$, one product formula iteration with exact evolutions. It is the unitary channel $\mathcal{U}_\text{PF}(\sigma)=U_\text{PF}\,\sigma\, U_\text{PF}^\dagger$ with
    \begin{equation}
        U_\text{PF}=e^{itH}e^{it\varrho}e^{-itH}e^{-it\varrho}=e^{t^2[\varrho,H]}+\mathcal{O}(t^3)\ .
    \end{equation}
    \item $\mathcal{V}_\text{PF}=\mathcal{H}_{-t}\circ\mathcal{D}^\varrho_{-t}\circ\mathcal{H}_{t}\circ\mathcal{D}^\varrho_{t}$, one product formula iteration where the evolutions generated by $\varrho$ are implemented with DME.
\end{itemize}
The generator always involves the input state $\varrho$, which is accessed only through its copies. We denote by $\mathcal{U}^N$ the $N$-fold composition of a channel $\mathcal{U}$ (i.e. $\mathcal{U}^N = \mathcal{U}\circ \mathcal{U} \circ\dots \circ \mathcal{U}$, composed $N$ times). Throughout, we set $t=\sqrt{s/N}$ so that $U_\text{PF}^N$ approximates $U_\text{DBI}$. The state prepared by the protocol is $\mathcal{V}_\text{PF}^N(\varrho)$, while the exact step gives $\varrho(s)=\mathcal{U}_\text{DBI}(\varrho)$.

\subsection{Proof strategy via energy error decomposition} We want to bound the difference between the energy of the implemented state and that of the exact step. Inserting the intermediate state $\mathcal{U}^N_\text{PF}(\varrho)$, we get
\begin{equation}
\begin{split}
    \left|\Tr\!\left(H\left(\mathcal{V}^N_\text{PF}(\varrho)-\mathcal{U}_\text{DBI}(\varrho)\right)\right)\right|
    &\leq \left|\Tr\!\left(H\left(\mathcal{V}^N_\text{PF}(\varrho)-\mathcal{U}^N_\text{PF}(\varrho)\right)\right)\right|
    +\left|\Tr\!\left(H\left(\mathcal{U}^N_\text{PF}(\varrho)-\mathcal{U}_\text{DBI}(\varrho)\right)\right)\right|\ .
\end{split}
\label{eq:R energy split}
\end{equation}
The first term is the error caused by DME, while the second is the error caused by the product formula approximation.

Both channels in the second term are unitary. For two unitaries $U$ and $V$, a state $\varrho$ and a Hermitian operator $H$, adding and subtracting $U\varrho V^\dagger$ gives $U\varrho U^\dagger-V\varrho V^\dagger=U\varrho(U-V)^\dagger+(U-V)\varrho V^\dagger$. Splitting $\varrho=\varrho^{1/2}\varrho^{1/2}$, using the cyclicity of the trace and the Cauchy--Schwarz inequality $|\Tr(XY^\dagger)|\leq\|X\|_2\|Y\|_2$, we obtain
\begin{equation}
\begin{split}
    \left|\Tr\!\left(H(U\varrho U^\dagger-V\varrho V^\dagger)\right)\right|
    &\leq \left|\Tr\!\left(HU\varrho^{1/2}\,\varrho^{1/2}(U-V)^\dagger\right)\right|
    +\left|\Tr\!\left(\varrho^{1/2}V^\dagger H\,(U-V)\varrho^{1/2}\right)\right| \\
    &\leq \left(\|HU\varrho^{1/2}\|_2+\|HV\varrho^{1/2}\|_2\right)\|(U-V)\varrho^{1/2}\|_2 \\
    &\leq \left(\|HU\varrho^{1/2}\|_2+\|HV\varrho^{1/2}\|_2\right)\|U-V\|_{\mathrm{op}}\ ,
\end{split}
\label{eq:R two unitaries}
\end{equation}
where we used $\|\varrho^{1/2}V^\dagger H\|_2=\|HV\varrho^{1/2}\|_2$ and $\|(U-V)\varrho^{1/2}\|_2\leq\|U-V\|_{\mathrm{op}}\|\varrho^{1/2}\|_2=\|U-V\|_{\mathrm{op}}$, since $\|\varrho^{1/2}\|_2=\sqrt{\Tr\varrho}=1$. The quantity $\|HU\varrho^{1/2}\|_2^2=\Tr(H^2\,U\varrho U^\dagger)$ is the second moment of the energy in the rotated state. This second moment depends on the origin of the energy. As both states have unit trace, the energy difference is unchanged if $H$ is shifted by a constant. Such a shift leaves $W=[\varrho,H]$ unchanged, so $U_\text{DBI}$ is unchanged. It multiplies $e^{\pm itH}$ by opposite global phases, which cancel in $U_\text{PF}$. We may thus replace $H$ in Eq.~\eqref{eq:R two unitaries} by the traceless Hamiltonian
\begin{equation}
    \tilde H=H-\frac{\Tr(H)}{D}\,\mathbb{I}\ .
\end{equation}
The second moment $\Tr(\tilde{H}^2\varrho)$ is then the energy variance around the spectral mean.
For the DME energy error term, we use Hölder's inequality: $|\Tr(H(\sigma_1-\sigma_2))|\leq\|H\|_{\mathrm{op}}\|\sigma_1-\sigma_2\|_1$. Combining everything, the energy error is bounded by
\begin{equation}
\begin{split}
    \left|\Tr\!\left(H\left(\mathcal{V}^N_\text{PF}(\varrho)-\mathcal{U}_\text{DBI}(\varrho)\right)\right)\right|
    \leq{}& \|H\|_{\mathrm{op}}\,\underbrace{\|\mathcal{V}^N_\text{PF}(\varrho)-\mathcal{U}^N_\text{PF}(\varrho)\|_1}_{\text{(I)}}\\
    &+\underbrace{\|U^N_\text{PF}-U_\text{DBI}\|_{\mathrm{op}}}_{\text{(II)}}\Big(\underbrace{\|\tilde HU_\text{DBI}\varrho^{1/2}\|_2}_{\text{(III)}}+\underbrace{\|\tilde HU^N_\text{PF}\varrho^{1/2}\|_2}_{\text{(IV)}}\Big)\ .
\end{split}
    \label{eq:R four terms}
\end{equation}
There are four quantities to bound: (I) the DME error, (II) the product formula error, (III) the energy dispersion after the exact step and (IV) the energy dispersion after the product formula iterations. We treat each of them in turn. Table~\ref{tab:R summary} summarizes the results of each part and how they combine into the final number of copies.

\begin{table}[ht]
\centering
\setlength{\tabcolsep}{4pt}
\renewcommand{\arraystretch}{1.6}
\begin{tabular}{|p{1.5cm}|p{5.25cm}|p{2.25cm}|p{7.2cm}|}
\hline
\textbf{Section} &  \textbf{Main focus} & \textbf{Proof} & \textbf{Final result} \\
\hline

Sec.~\ref{App:DME_error}& (I) DME error accumulated over the $2N$ DME calls & Eq.~\eqref{eq:R DME error} &
$\displaystyle \|\mathcal{V}^N_\text{PF}(\varrho)-\mathcal{U}^N_\text{PF}(\varrho)\|_1\leq\frac{12s}{M}$ \\ \hline

Sec.~\ref{App:Group_comm_error}&(II) Product formula error & Eq.~\eqref{eq:R GC error} \newline (Refs.~\cite{Gluza_2024,Suzuki_2025}) &
$\displaystyle \|U^N_\text{PF}-U_\text{DBI}\|_{\mathrm{op}}\leq\frac{s^{3/2}}{\sqrt N}\,\Gamma$ \\
\cline{2-4}
&(III) Energy dispersion after the exact step & Eq.~\eqref{eq:R DBI spread} &
$\displaystyle \|\tilde HU_\text{DBI}\varrho^{1/2}\|_2\leq\|\tilde H\varrho^{1/2}\|_2+s\Gamma$ \\
\cline{2-4}
&(IV) Energy dispersion after $N$ product formula iterations & Eq.~\eqref{eq:R GCI spread} &
$\displaystyle \|\tilde HU^N_\text{PF}\varrho^{1/2}\|_2\leq \|\tilde{H}\varrho^{1/2}\|_2+s\Gamma$\\
\hline

\end{tabular}
\caption{\textbf{Summary of the derivation of the number of copies.} Each row states the quantity bounded, where it is proven and the resulting bound. Parts (I)--(IV) bound the four quantities of Eq.~\eqref{eq:R four terms} for an arbitrary state. They are combined in Prop.~\ref{prop:R energy error}, and evaluated for Haar-random states to obtain Thm.~\ref{thm:copies_main}. Here $\tilde H=H-\Tr(H)\mathbb{I}/D$ and $\Gamma=\|[H,[H,\varrho]]\|_{\mathrm{op}}+\|[\varrho,[\varrho,H]]\|_{\mathrm{op}}$.}
\label{tab:R summary}
\end{table}

\subsection{(I) Bounding the DME error}
\label{App:DME_error}

We now bound the error caused by replacing the exact evolutions $\mathcal{R}^\varrho_{\pm t}$ with their DME approximations. We remain at first agnostic about the implementation of $\mathcal{D}^\varrho_t$, and only specify it later.

\emph{Diamond norm.} To remove the dependence on the state, we use the diamond norm. For a map $\Phi$ acting on a $D$-dimensional system, it is defined as
\begin{equation}
    \|\Phi\|_\diamond=\sup_{\|\sigma\|_1\leq1}\|(\Phi\otimes\mathbb{I})(\sigma)\|_1\ ,
\end{equation}
where $\sigma$ acts on the system and a reference of the same dimension. The diamond norm is submultiplicative and equal to one for channels. Hence, for channels $\Phi_i,\Psi_i$, adding and subtracting the mixed compositions gives the telescoping bound
\begin{equation}
    \|\Phi_1\circ\cdots\circ\Phi_K-\Psi_1\circ\cdots\circ\Psi_K\|_\diamond\leq\sum_{i=1}^K\|\Phi_i-\Psi_i\|_\diamond\ .
    \label{eq:R telescoping}
\end{equation}
Applying it to the $N$ iterations, we get
\begin{equation}
    \|\mathcal{V}^N_\text{PF}(\varrho)-\mathcal{U}^N_\text{PF}(\varrho)\|_1\leq\|\mathcal{V}^N_\text{PF}-\mathcal{U}^N_\text{PF}\|_\diamond\leq N\,\|\mathcal{V}_\text{PF}-\mathcal{U}_\text{PF}\|_\diamond\ .
\end{equation}

\emph{One iteration.} We expand each iteration into its constituents. As $\mathcal{H}_{-t}$ is a unitary channel, it leaves the diamond norm unchanged, so
\begin{equation}
\begin{split}
    \|\mathcal{V}_\text{PF}-\mathcal{U}_\text{PF}\|_\diamond
    &=\|\mathcal{H}_{-t}\circ\left(\mathcal{D}^\varrho_{-t}\circ\mathcal{H}_t\circ\mathcal{D}^\varrho_t-\mathcal{R}^\varrho_{-t}\circ\mathcal{H}_t\circ\mathcal{R}^\varrho_t\right)\|_\diamond\\
    &=\|\mathcal{D}^\varrho_{-t}\circ\mathcal{H}_t\circ\mathcal{D}^\varrho_t-\mathcal{R}^\varrho_{-t}\circ\mathcal{H}_t\circ\mathcal{R}^\varrho_t\|_\diamond\ .
\end{split}
\end{equation}
We rewrite this expression only in terms of differences between the approximate and exact evolutions. We add and subtract $\mathcal{D}^\varrho_{-t}\circ\mathcal{H}_t\circ\mathcal{R}^\varrho_t$,
\begin{equation}
\begin{split}
    \|\mathcal{D}^\varrho_{-t}\circ\mathcal{H}_t\circ\mathcal{D}^\varrho_t-\mathcal{R}^\varrho_{-t}\circ\mathcal{H}_t\circ\mathcal{R}^\varrho_t\|_\diamond
    &=\|\mathcal{D}^\varrho_{-t}\circ\mathcal{H}_t\circ\mathcal{D}^\varrho_t-\mathcal{D}^\varrho_{-t}\circ\mathcal{H}_t\circ\mathcal{R}^\varrho_t+\mathcal{D}^\varrho_{-t}\circ\mathcal{H}_t\circ\mathcal{R}^\varrho_t-\mathcal{R}^\varrho_{-t}\circ\mathcal{H}_t\circ\mathcal{R}^\varrho_t\|_\diamond\\
    &\leq\|\mathcal{D}^\varrho_{-t}\circ\mathcal{H}_t\|_\diamond\,\|\mathcal{D}^\varrho_t-\mathcal{R}^\varrho_t\|_\diamond+\|\mathcal{D}^\varrho_{-t}-\mathcal{R}^\varrho_{-t}\|_\diamond\,\|\mathcal{H}_t\circ\mathcal{R}^\varrho_t\|_\diamond\\
    &=\|\mathcal{D}^\varrho_t-\mathcal{R}^\varrho_t\|_\diamond+\|\mathcal{D}^\varrho_{-t}-\mathcal{R}^\varrho_{-t}\|_\diamond\ ,
\end{split}
\end{equation}
where in the second line we used submultiplicativity of the norm and in the last line we used that $\mathcal{D}^\varrho_{-t}\circ\mathcal{H}_t$ and $\mathcal{H}_t\circ\mathcal{R}^\varrho_t$ are quantum channels implying their diamond norm is 1. The DME error bounds derived below do not depend on the sign of $t$, so the total DME error is bounded by
\begin{equation}
    \|\mathcal{V}^N_\text{PF}(\varrho)-\mathcal{U}^N_\text{PF}(\varrho)\|_1\leq2N\,\|\mathcal{D}^\varrho_t-\mathcal{R}^\varrho_t\|_\diamond\ .
    \label{eq:R DME N calls}
\end{equation}

\emph{DME channel.} We now specify $\mathcal{D}^\varrho_t$, following~\cite{Lloyd_2014,Kimmel_2017}. One copy of $\varrho$ in an ancillary register $A$ is evolved together with the target $\sigma$ under the SWAP operator $S$ for a time $\tau$, after which the ancilla is discarded. Since $S^2=\mathbb{I}$, we have $e^{-i\tau S}=\cos(\tau)\mathbb{I}-i\sin(\tau)S$. Using $\Tr_A\!\big(S(\varrho\otimes\sigma)S\big)=\varrho$, $\Tr_A\!\big((\varrho\otimes\sigma)S\big)=\sigma\varrho$ and $\Tr_A\!\big(S(\varrho\otimes\sigma)\big)=\varrho\sigma$, the resulting channel is
\begin{equation}
    \mathcal{E}^\varrho_\tau(\sigma)=\Tr_A\!\left(e^{-i\tau S}(\varrho\otimes\sigma)e^{i\tau S}\right)
    =\cos^2(\tau)\,\sigma+\sin^2(\tau)\,\varrho-i\sin(\tau)\cos(\tau)[\varrho,\sigma]
    =\sigma-i\sin(\tau)[\varrho,\sigma]+\mathcal{O}(\tau^2)\ ,
\end{equation}
which coincides with $\mathcal{R}^\varrho_\tau(\sigma)=\sigma-i\tau[\varrho,\sigma]+\mathcal{O}(\tau^2)$ to first order. Repeating it $M$ times with $\tau=t/M$, each time with a fresh copy, defines the DME channel
\begin{equation}
    \mathcal{D}^\varrho_t=\left(\mathcal{E}^\varrho_{t/M}\right)^M\ ,
\end{equation}
which consumes $M$ copies of $\varrho$.

\emph{Single copy.} To evaluate the diamond norm of the channels $\mathcal{E}^\varrho_\tau$ and $\mathcal{R^\varrho_\tau}$, we must consider their action on an extended system $1$ and $2$. Let $\sigma_{12}=\sum_{ii'jj'}^Dc_{ii'jj'}\,\ket{i}\bra{i'}_1\otimes\ket{j}\bra{j'}_2$. By linearity
\begin{equation}
\begin{split}
    (\mathcal{E}^\varrho_\tau\otimes\mathbb{I})(\sigma_{12})
    &=\sum_{ii'jj'}c_{ii'jj'}\,\mathcal{E}^\varrho_\tau(\ket{i}\bra{i'}_1)\otimes\ket{j}\bra{j'}_2\\
    &=\sum_{ii'jj'}c_{ii'jj'}\left(\cos^2(\tau)\,\ket{i}\bra{i'}_1+\sin^2(\tau)\,\delta_{ii'}\,\varrho-i\sin(\tau)\cos(\tau)[\varrho,\ket{i}\bra{i'}_1]\right)\otimes\ket{j}\bra{j'}_2\\
    &=\cos^2(\tau)\,\sigma_{12}+\sin^2(\tau)\,\varrho\otimes\sigma_2-i\sin(\tau)\cos(\tau)[\tilde\varrho,\sigma_{12}]\ ,
\end{split}
\end{equation}
where we denoted $\sigma_2=\Tr_1(\sigma_{12})=\sum_{ijj'}c_{iijj'}\ket{j}\bra{j'}_2$ and $\tilde\varrho=\varrho\otimes\mathbb{I}$. By the same development, the exact density exponentiation gives
\begin{equation}
    (\mathcal{R}^\varrho_\tau\otimes\mathbb{I})(\sigma)=e^{-i\tau\tilde\varrho}\sigma e^{i\tau\tilde\varrho}\ .
\end{equation}
We can  Taylor expand this expression with the integral form of the remainder
\begin{equation}
    e^{-i\tau\tilde\varrho}\sigma e^{i\tau\tilde\varrho}=\sigma-i\tau[\tilde\varrho,\sigma]-\int_0^\tau(\tau-u)\,e^{-iu\tilde\varrho}[\tilde\varrho,[\tilde\varrho,\sigma]]e^{iu\tilde\varrho}\,du\ .
\end{equation}
We can now bound the diamond norm of the difference of the two channels term by term
\begin{equation}
\begin{split}
    \|\mathcal{E}^\varrho_\tau-\mathcal{R}^\varrho_\tau\|_\diamond
    &=\sup_{\|\sigma\|_1\leq1}\Big\|\cos^2(\tau)\,\sigma+\sin^2(\tau)\,\varrho\otimes\sigma_2-i\sin(\tau)\cos(\tau)[\tilde\varrho,\sigma]-\sigma+i\tau[\tilde\varrho,\sigma]\\
    &\hspace{6em}+\int_0^\tau(\tau-u)\,e^{-iu\tilde\varrho}[\tilde\varrho,[\tilde\varrho,\sigma]]e^{iu\tilde\varrho}\,du\Big\|_1\\
    &\leq\sup_{\|\sigma\|_1\leq1}\left(\sin^2(\tau)\,\|\varrho\otimes\sigma_2-\sigma\|_1+|\sin(\tau)\cos(\tau)-\tau|\,\|[\tilde\varrho,\sigma]\|_1+\frac{\tau^2}{2}\|[\tilde\varrho,[\tilde\varrho,\sigma]]\|_1\right)\\
    &\leq2\sin^2(\tau)+2|\sin(\tau)\cos(\tau)-\tau|+2\tau^2\ .
\end{split}
\end{equation}
In the last line, we used that $\|\varrho\otimes\sigma_2-\sigma\|_1\leq2$, and that $\|[A,B]\|_1\leq2\|A\|_{\mathrm{op}}\|B\|_1$ with $\|\tilde\varrho\|_{\mathrm{op}}=\|\varrho\|_{\mathrm{op}}\leq1$, so that $\|[\tilde\varrho,\sigma]\|_1\leq2$ and $\|[\tilde\varrho,[\tilde\varrho,\sigma]]\|_1\leq4$. Finally, $\sin^2(\tau)\leq\tau^2$ and $|\sin(\tau)\cos(\tau)-\tau|=|\tfrac12\sin(2\tau)-\tau|\leq\tfrac23|\tau|^3\leq\tau^2$ for $|\tau|\leq1$, which gives
\begin{equation}
    \|\mathcal{E}^\varrho_\tau-\mathcal{R}^\varrho_\tau\|_\diamond\leq2\tau^2+2\tau^2+2\tau^2=6\tau^2\ .
\end{equation}

\emph{$M$ copies.} Channel $\mathcal{D}^{\varrho}_t$ uses $M$ copies, each with $\tau=t/M$. As $\mathcal{R}^\varrho_t=(\mathcal{R}^\varrho_{t/M})^M$, the telescoping bound of Eq.~\eqref{eq:R telescoping} gives
\begin{equation}
    \|\mathcal{D}^\varrho_t-\mathcal{R}^\varrho_t\|_\diamond=\|(\mathcal{E}^\varrho_{t/M})^M-(\mathcal{R}^\varrho_{t/M})^M\|_\diamond\leq M\,\|\mathcal{E}^\varrho_{t/M}-\mathcal{R}^\varrho_{t/M}\|_\diamond\leq M\cdot6\left(\frac tM\right)^2=\frac{6t^2}{M}\ .
\end{equation}

\emph{Final bound on the DME error term (I).} Inserting this bound into Eq.~\eqref{eq:R DME N calls} and using $t^2=s/N$, with $N$ being the number of product formula iterations, we obtain
\begin{equation}
    \|\mathcal{V}^N_\text{PF}(\varrho)-\mathcal{U}^N_\text{PF}(\varrho)\|_1\leq2N\cdot\frac{6t^2}{M}=\frac{12s}{M}\ ,
    \label{eq:R DME error}
\end{equation}
which does not depend on $N$.

\subsection{Bounding errors (II), (III) and (IV) arising in  the  commutator exponential approximation}
\label{App:Group_comm_error}

\textbf{(II) Product formula error:} 
From~\cite{Gluza_2024,Suzuki_2025}, $N$ product formula iterations with $t=\sqrt{s/N}$ approximate the commutator exponential with error
\begin{equation}
    \|U^N_\text{PF}-U_\text{DBI}\|_{\mathrm{op}}\leq\frac{s^{3/2}}{\sqrt N}\,\Gamma,\qquad
    \Gamma=\|[H,[H,\varrho]]\|_{\mathrm{op}}+\|[\varrho,[\varrho,H]]\|_{\mathrm{op}}\ .
    \label{eq:R GC error}
\end{equation}

\textbf{(III) Energy dispersion after the exact step:} We bound $\|\tilde HU_\text{DBI}\varrho^{1/2}\|_2=\|\tilde He^{sW}\varrho^{1/2}\|_2$. Denoting $Y(s)=\tilde He^{sW}\varrho^{1/2}$, we have
\begin{equation}
\begin{split}
    \partial_sY&=\tilde HWe^{sW}\varrho^{1/2}\\
    &=W\tilde He^{sW}\varrho^{1/2}+[\tilde H,W]e^{sW}\varrho^{1/2}\\
    &=WY+[\tilde H,W]e^{sW}\varrho^{1/2}\ .
\end{split}
\end{equation}
Taking now the derivative of the norm of interest, we get
\begin{equation}
    \partial_s\|Y\|_2^2=2\,\mathrm{Re}\Tr\big(Y^\dagger\partial_sY\big)=2\,\mathrm{Re}\Tr\big(Y^\dagger WY\big)+2\,\mathrm{Re}\Tr\big(Y^\dagger[\tilde H,W]e^{sW}\varrho^{1/2}\big)\ .
\end{equation}
As $W$ is anti-Hermitian, $\Tr(Y^\dagger WY)^*=\Tr(Y^\dagger W^\dagger Y)=-\Tr(Y^\dagger WY)$, so this trace is purely imaginary and the first term vanishes. For the second term, we use the Cauchy--Schwarz inequality and Hölder inequality,
\begin{equation}
\begin{split}
    \mathrm{Re}\Tr\big(Y^\dagger[\tilde H,W]e^{sW}\varrho^{1/2}\big)&\leq\|Y\|_2\,\|[\tilde H,W]e^{sW}\varrho^{1/2}\|_2\\
    &\leq\|Y\|_2\,\|[\tilde H,W]\|_{\mathrm{op}}\,\|e^{sW}\varrho^{1/2}\|_2\\
    &=\|Y\|_2\,\|[\tilde H,W]\|_{\mathrm{op}}\ ,
\end{split}
\end{equation}
where we used that $e^{sW}$ is unitary and $\|\varrho^{1/2}\|_2=1$. Since $\partial_s\|Y\|_2^2=2\|Y\|_2\,\partial_s\|Y\|_2$, we have, wherever $\|Y\|_2\neq0$,
\begin{equation}
\begin{split}
    \partial_s\|Y\|_2\leq\|[\tilde H,W]\|_{\mathrm{op}}\ .\\
\end{split}
\end{equation}
From $\|Y(s)\|_2-\|Y(0)\|_2=\int_0^s\partial_{s'}\|Y(s')\|_2\,ds'$, we have
\begin{equation}
    \|\tilde HU_\text{DBI}\varrho^{1/2}\|_2\leq\|\tilde H\varrho^{1/2}\|_2+s\,\|[\tilde H,[\tilde H,\varrho]]\|_{\mathrm{op}} \leq \|\tilde{H}\varrho^{1/2}\|_2+s\Gamma\ ,
    \label{eq:R DBI spread}
\end{equation}
where $[\tilde H,W]=[H,[\varrho,\tilde H]]=-[\tilde H,[\tilde H,\varrho]]$ and we add $\|[\varrho,[\varrho,H]]\|_{\mathrm{op}}$ to express the bound as a function of $\Gamma$ for the last inequality. Therefore, the energy dispersion can grow at most linearly in $s$, with a rate given by the double commutator.

\textbf{(IV) Energy dispersion after the product formula iterations:} In what follows, we will denote $\varrho_H = e^{itH}\varrho e^{-itH}$.
We rewrite $\|\tilde{H}U_{\rm PF}^N\varrho^{1/2}\|_2$ by expressing $HU_{\rm PF}=U_{\rm PF}H+[H,U_{\rm PF}]$. This gives 
\begin{equation}
\begin{split}
     \|\tilde{H}U_{\rm PF}^N\varrho^{1/2}\|_2 &=  \|U_{\rm PF}\tilde{H}U_{\rm PF}^{N-1}\varrho^{1/2}+[H,U_{\rm PF}]U_{\rm PF}^{N-1}\varrho^{1/2}\|_2 \\ 
     &\leq \|\tilde{H}U_{\rm PF}^{N-1}\varrho^{1/2}\|_2+\|[H,U_{\rm PF}]\|_{\mathrm{op}}\|U_{\rm PF}^{N-1}\varrho^{1/2}\|_2\\ 
     &\leq  \|\tilde{H}U_{\rm PF}^{N-1}\varrho^{1/2}\|_2+\|[H,U_{\rm PF}]\|_{\mathrm{op}}\ ,
\end{split}
\end{equation}
where we use the triangle inequality, the Hölder inequality, and $\|U\varrho^{1/2}\|_{2}=1$ for any unitary $U$ to get the inequalities. Recursively, this bound gives 
\begin{equation}
     \|\tilde{H}U_{\rm PF}^N\varrho^{1/2}\|_2 \leq \|\tilde{H}\varrho^{1/2}\|_2 +N\|[H,U_{\rm PF}]\|_{\mathrm{op}}\ .
\end{equation}

To deal with the norm $[H,U_{\rm PF}]$, we take $U_{\rm PF}=A\ad B$ for $A=e^{-it\varrho_H}$ and $B=e^{-it\varrho}$. Then, we have
\begin{equation}
    [H,U_{\text{PF}}]=[H,A\ad B]= A\ad (A H A\ad-B HB\ad )B \ ,
\end{equation}
using $A\ad A =B\ad B =\mathbb{I}$. After that, the Taylor expansion with the Lagrange remainder in the integral form of each term gives 
\begin{equation}
    e^{-it\sigma}H e^{it\sigma}= H -it [\sigma,H] + t^2 \int_{0}^1 dx(1-x)e^{-ixt\sigma}[\sigma,[\sigma,H]]e^{ixt\sigma}\ .
\end{equation}
Since $\|\int_{0}^1 dx(1-x)e^{-ixt\sigma}[\sigma,[\sigma,H]]e^{ixt\sigma}\|_{\mathrm{op}} \leq \|[\sigma,[\sigma,H]]\|_{\mathrm{op}}$, we obtain 
\begin{equation}
\begin{split}
    \|[H,U_{\rm PF}]\|_{\mathrm{op}} &\leq \| -it[\varrho_H-\varrho,H]+t^2([\varrho_H,[\varrho_H,H]] - [\varrho,[\varrho,H]])\|_{\mathrm{op}} \\
    &\leq t\|[\varrho_H-\varrho,H]\|_{\mathrm{op}}+t^2\|[\varrho,[\varrho,H]]\|_{\mathrm{op}} \ , \label{eq:appx-norm-comm-int1}
\end{split}
\end{equation}
using the triangle inequality and the fact that $\|[\varrho_H,[\varrho_H,H]]\|_{\mathrm{op}} = \|[\varrho,[\varrho,H]]\|_{\mathrm{op}}$. We bound the first term in Eq.~\eqref{eq:appx-norm-comm-int1} by noting that
    \begin{equation}
        \varrho_H-\varrho = \int_0^t\partial_u(e^{iuH}\varrho e^{-iuH})du=i\int_{0}^te^{iuH}[H,\varrho]e^{-iuH}du\ ,
    \end{equation}
allowing us to write
\begin{equation}
    \|[\varrho_H-\varrho,H]\|_{\mathrm{op}}\leq t\|[[H,\varrho],H]\|_{\mathrm{op}} =t\|[H,[H,\varrho]]\|_{\mathrm{op}}\ .
\end{equation}

Therefore, we have 
\begin{equation}
\label{eq:R GCI spread}
\begin{split}
    \|\tilde{H}U_{\rm PF}^N\varrho^{1/2}\|_2 \leq \|\tilde{H}\varrho^{1/2}\|_2 +N\|[H,U_{\rm PF}]\|_{\mathrm{op}}\leq \|\tilde{H}\varrho^{1/2}\|_2+Nt^2\Gamma = \|\tilde{H}\varrho^{1/2}\|_2+s\Gamma\ .
\end{split}
\end{equation}

\subsection{Summary}

Inserting Eqs.~\eqref{eq:R DME error}, ~\eqref{eq:R GC error}, ~\eqref{eq:R DBI spread} and~\eqref{eq:R GCI spread} into Eq.~\eqref{eq:R four terms} gives the following instance-dependent result.

\begin{prop}\textup{\textbf{(Energy error of an implemented step).}}\label{prop:R energy error}
    Let $\varrho$ be a quantum state and $H$ a Hamiltonian with $\tilde H=H-\Tr(H)\mathbb{I}/D$. Implementing the step $\varrho(s)$ with $N$ product formula iterations and $M$ copies per DME call, with $\sqrt{s/N}\leq M$, prepares a state $\tilde\varrho=\mathcal{V}^N_\text{PF}(\varrho)$ that satisfies
    \begin{equation}
        \left|\Tr\!\left(H(\tilde\varrho-\varrho(s))\right)\right|\leq\frac{12\,s\,\|H\|_{\mathrm{op}}}{M}+2\Big(\|\tilde H\varrho^{1/2}\|_2+s\Gamma\Big)\frac{s^{3/2}\,\Gamma}{\sqrt N}\ .
    \end{equation}
    The protocol consumes $2NM$ copies of $\varrho$.
\end{prop}

Suppose we want to extract an energy of at least $(1-\vep)\Delta$ given that $E(0)-E(s) \geq \Delta$, we need 
\begin{equation}
\label{eq:appx-compiled-error}
    |\Tr(H(\tilde{\varrho}-\varrho(s)))| \leq \vep \Delta\ 
\end{equation}
because $E(0)-\Tr(\tilde{\varrho} H)= E(0) - E(s) + E(s) - \Tr(\tilde{\varrho}H)\geq (1-\vep)\Delta$. For concreteness, we set $\vep=\frac 12 $. Thus, we require
\begin{equation}
\label{eq:appx-resource-require}
\begin{split}
    \frac{12s\|H\|_{\mathrm{op}}}{M}\leq \frac{\Delta}{4} \;\quad &\text{so that}\quad 
    M \geq \frac{48s\|H\|_{\mathrm{op}}}{\Delta} \ ,\\
   \frac{2s^{3/2}\Gamma}{\sqrt{N}}(\|\tilde H\varrho^{1/2}\|_2+s\Gamma)\leq \frac{\Delta}4\;\quad&\text{so that}\quad N\geq \frac{64 s^3\Gamma^2(\|\tilde H\varrho^{1/2}\|_2+s\Gamma)^2}{{\Delta^2}}\ .
\end{split}
\end{equation}

\subsection{Example: Pure state}
We consider the previous bounds for pure states: $\varrho=\ketbraq{\psi}$, for which $\gamma=1$. Let $V=\langle H^2\rangle_\psi-\langle H\rangle_\psi^2$ be the energy variance and $\kappa=\langle(H-\langle H\rangle_\psi)^4\rangle_\psi/V^2$ the kurtosis of $\ket{\psi}$. Since
\begin{equation}
    \|W\|_2=\sqrt{2V}\ ,\qquad \|[H,W]\|_2=\sqrt{2(\kappa+3)}\,V\ ,
\end{equation}
the time-step $s_*$ and lower bound on energy decrease are
\begin{equation}
    s_*=\frac{1}{2\sqrt{(\kappa+3)V}}\ ,\qquad \Delta=\frac{\sqrt{V}}{2\sqrt{\kappa+3}}\ .
\end{equation}
Furthermore, $\|\tilde H\varrho^{1/2}\|_2=\sqrt{V}$.
Using $\Gamma\leq\|[H,W]\|_2+2\|W\|_2=\sqrt{2V}\left(\sqrt{(\kappa+3)V}+2\right)$, we immediately get $s_*\Gamma\leq\sqrt{V/2}+\sqrt{2/(\kappa+3)}$. The condition on $M$ can be easily evaluated to 
\begin{equation}
    M \geq \frac{48\|H\|_{\mathrm{op}}}{V}\ .
\end{equation}
The condition on $N$ is 
\begin{equation}
    N\geq\frac{64\left(\sqrt{(\kappa+3)V}+2\right)^2}{\sqrt{\kappa+3}\,V^{3/2}}\left(\Big(1+\frac{1}{\sqrt2}\Big)\sqrt{V}+\sqrt{\frac{2}{\kappa+3}}\right)^2\ .
\end{equation}
The leading term is
\begin{equation}
    N\geq 64\Big(1+\frac{1}{\sqrt2}\Big)^2\sqrt{(\kappa+3)V}+\mathcal{O}(1) ,
\end{equation}
so for bounded kurtosis the number of product formula iterations scales as $N=\mathcal{O}(\sqrt{V})$, the same scaling as the guaranteed decrease $\Delta$.

\subsection{Example: Haar-random states (Proof of Theorem~\ref{thm:copies_main})}

Here, we evaluate the expectation value of the energy error of the implemented step over a quantum state drawn from the state 2-design, $\nu$, for any learning rate $s$. In particular, we want to compute 
\begin{equation}
     {\Ebb}_{\varrho\sim\nu}|\Tr(H(\tilde{\varrho}-\varrho(s)))| \leq {\Ebb}_{\varrho\sim\nu}\left[\frac{12 s \|H\|_{\mathrm{op}}}{M}+2(\|\tilde H\varrho^{1/2}\|_2+s\Gamma)\frac{s^{3/2}\,\Gamma}{\sqrt N}\right]\ .
\end{equation}
Since the first term does not depend on the state, we only need to consider 
\begin{equation}
    {\Ebb}_{\varrho\sim\nu}[\|\tilde{H}\varrho^{1/2}\|_2\Gamma] \leq \sqrt{{\Ebb}_{\varrho\sim\nu}[\|\tilde{H}\varrho^{1/2}\|^2_2]{\Ebb}_{\varrho\sim\nu}[\Gamma^2]} \quad{\rm and}\quad {\Ebb}_{\varrho\sim\nu}[\Gamma^2]\ .
\end{equation}
For $A=\|[H,[H,\varrho]]\|_{2}^2$, we bound
\begin{equation}
\begin{split}
    \Gamma &= \|[H,[H,\varrho]]\|_{\mathrm{op}}+\|[[H,\varrho],\varrho]\|_{\mathrm{op}} \\ 
    &\leq \left(\|[H,[H,\varrho]]\|_{\mathrm{op}}+2\sqrt{\gamma\|[H,[H,\varrho]]\|_{\mathrm{op}}}\right) \\ 
    &\leq A^{1/2}+2\sqrt{\gamma}A^{1/4}\ ,
\end{split}
\end{equation}
where we use
\begin{equation}
\|[[H,\varrho],\varrho]\|_{\mathrm{op}}\leq \|[[H,\varrho],\varrho]\|_2\leq 2\|\varrho\|_{2}\|[H,\varrho]\|_{2}\leq 2\sqrt{\gamma \|[H,[H,\varrho]]\|_{\mathrm{op}}}\ ,
\end{equation}
where the last inequality comes from 
\begin{equation}
\|W\|_2^2=2\Tr(H^2\varrho^2-\varrho H \varrho H)=\Tr(\varrho[H,[H,\varrho]])\leq \|\varrho\|_1\|[H,[H,\varrho]]\|_{\mathrm{op}}\ .
\end{equation}
(see Eq.~\eqref{eq:appx_evaluate_norm_W}). Since the function $f(x)=x^{p}$ is concave for $0\leq p\leq 1$, Jensen's inequality gives $\Ebb[x^p]\leq \Ebb[x]^p$. So
\begin{equation}
\begin{split}
    \Ebb[\Gamma^2]&\leq \Ebb[A]+4\sqrt{\gamma}\Ebb[A^{3/4}]+4\gamma \Ebb[A^{1/2}]\\
    &\leq \Ebb[A]+4\sqrt{\gamma}\Ebb[A]^{3/4}+4\gamma\Ebb[A]^{1/2}\\
    &=\left(\Ebb[A]^{1/2}+2\sqrt{\gamma}\Ebb[A]^{1/4}\right)^2=:\bar{\Gamma}^2\ .
\end{split}
\end{equation}

Now, we evaluate the desired expectation by recalling Eq.~\eqref{eq:appx-haar-[H,W]} such that $\Ebb_{\varrho\sim\nu}[A]=2\alpha\sigma_H^2(\kappa_{H}+3)$ for $\alpha = \frac{D(D\gamma-1)}{D^2-1}$ and noting that
\begin{equation}
   \Ebb_{\varrho\sim\nu} \|\tilde{H}\varrho^{1/2}\|_2^2=\Tr(\Ebb_{\varrho\sim\nu}[\varrho]\tilde{H}^2)=\sigma_H\ .
\end{equation}
This gives 
\begin{equation}
    \bar{\Gamma} = \sqrt{2\alpha(\kappa_H+3)}\,\sigma_H\beta \ ,
\end{equation}
for $\beta = 1+\frac{2\sqrt{\gamma}}{(2\alpha\sigma_H^2(\kappa_H+3))^{1/4}}$\ ,
and
\begin{equation}
     {\Ebb}_{\varrho\sim\nu}|\Tr(H(\tilde{\varrho}-\varrho(s)))| \leq \frac{12s\|H\|_{\mathrm{op}}}{M}+\frac{2s^{3/2}\bar{\Gamma}}{\sqrt{N}}(\sqrt{\sigma_H}+s\bar{\Gamma})\ .
\end{equation}

We can now prove the resource estimate of the main text (Theorem~\ref{thm:copies_main}), which we restate here.
\begin{theorem}\textup{\textbf{(Typical copy complexity).}}\label{thm:appx-copies}
    Let $\varrho=U\varrho_0U^\dagger$ with $U\sim\mathrm{Haar}$ and $H$ be as in Theorem~\ref{thm:appx-haar}, with $\gamma>1/D$, and let
    \begin{equation}
        \bar{\Delta}=\frac{\alpha\sqrt{\sigma_H}}{2\sqrt{\gamma(\kappa_H+3)}}\ ,\qquad \bar{s}=\frac{1}{2\sqrt{\gamma\sigma_H(\kappa_H+3)}}\ .
    \end{equation}
    One DB-ergotropy step with time-step $\bar{s}$, $N$ product formula iterations and $M$ copies per DME call extracts on average at least $\bar{\Delta}/2$ for
    \begin{equation}
    \label{eq:appx-copies-NM}
        N=\left\lceil\frac{64\,\beta^2}{\alpha}\sqrt{\frac{\sigma_H(\kappa_H+3)}{\gamma}}\left(1+\beta\sqrt{\frac{\alpha}{2\gamma}}\right)^2\right\rceil\ ,\qquad
        M=\left\lceil\frac{48\,\|H\|_{\mathrm{op}}}{\alpha\sigma_H}\right\rceil\ ,
    \end{equation}
    where $\beta=1+2\sqrt{\gamma}/(2\alpha\sigma_H^2(\kappa_H+3))^{1/4}$. The step consumes $n_{\rm copies}=2NM$ copies of $\varrho$.
\end{theorem}
\begin{proof}
    We first show that the exact step extracts at least $\bar{\Delta}$ on average. From Eq.~\eqref{eq:appx-bound-exact-energy-diff} and the Cauchy--Schwarz inequality, we have
    \begin{equation}
    \begin{split}
        \Ebb [E(0)-E(s)] &\geq s\Ebb[\|W\|_2^2]-s^2\sqrt{\gamma}\,\Ebb[\|[H,W]\|_2\|W\|_2]\\
        &\geq s\Ebb[\|W\|_2^2]\left(1-s\sqrt{\gamma \frac{\Ebb[\|[H,W]\|_2^2]}{\Ebb[\|W\|^2_2]}}\right) \\
        &= 2s\alpha\sigma_H \left(1-s\sqrt{\gamma\sigma_H(\kappa_H+3)}\right)\ ,
    \end{split}
    \end{equation}
    which is maximized at $s=\bar{s}$, where it equals $\bar{\Delta}$. It remains to choose $N$ and $M$ such that the average energy error is at most $\bar{\Delta}/2$. Taking the conditions of Eq.~\eqref{eq:appx-resource-require} with $s=\bar{s}$, $\Delta=\bar{\Delta}$ and the averaged quantities $\bar{\Gamma}$ and $\sqrt{\sigma_H}$ in place of $\Gamma$ and $\|\tilde H\varrho^{1/2}\|_2$, we require
    \begin{equation}
        M\geq\frac{48\,\bar{s}\,\|H\|_{\mathrm{op}}}{\bar{\Delta}}\ ,\qquad
        N\geq\frac{64\,\bar{s}^3\bar{\Gamma}^2\left(\sqrt{\sigma_H}+\bar{s}\bar{\Gamma}\right)^2}{\bar{\Delta}^2}\ .
    \end{equation}
    Plugging in
    \begin{equation}
        \frac{\bar{s}}{\bar{\Delta}}=\frac{1}{\alpha\sigma_H}\ ,\qquad
        \bar{s}\bar{\Gamma}=\beta\sqrt{\frac{\alpha\sigma_H}{2\gamma}}\ ,
    \end{equation}
    gives Eq.~\eqref{eq:appx-copies-NM}. 
\end{proof}

For $L\to \infty$, we have $\alpha \to \gamma $. For local Hamiltonians, the kurtosis is bounded independently of $\gamma$ and $L$ (Proposition~\ref{prop:appx-kurtosis-local}), while $\|H\|_{\mathrm{op}}=\OC(L)$ and $\sigma_H=\Theta(L)$. In this limit, we have $\beta = \OC(1)$. Consequently, we have 
\begin{equation}
    M=\OC\left(\frac{1}{\gamma}\right) \quad,\quad N=\OC\left(\frac{\sqrt{L}}{\gamma^{3/2}}\right)\quad,\text{ and}\quad n_{\rm copies}=\OC\left(
    \frac{\sqrt{L}}{\gamma^{5/2}}\right)\ .
\end{equation}

\end{document}